\documentclass[twocolumn]{aastex701}
\usepackage{CJKutf8}
\usepackage{amsmath,amsxtra,amssymb,latexsym,amscd,amsthm}
\usepackage{mathrsfs}
\usepackage[mathscr]{eucal}
\usepackage{makeidx}
\usepackage{soul}
\usepackage{graphicx}
\usepackage{subfigure}
\usepackage{booktabs}
\usepackage{multirow}
\usepackage{threeparttable}
\usepackage{hyperref}
\usepackage{comment}
\usepackage[T1]{fontenc}

\newcommand{\mbs}[1]{\boldsymbol{#1}}

\newcommand{\tx}[1]{\text{#1}}
\newcommand{\pt}{\partial}

\newcommand{\mca}[1]{\mathcal{#1}}

\graphicspath{{./}{figures/}}

\shorttitle{Leaky Dust Traps II}
\shortauthors{Yu, Li, \& Lee}

\begin{document}

\title{Leaky Dust Traps in Planet-Embedded Protoplanetary Disks:\\ Robust Leakage across Codes and Dust-Diffusion Closures}

\author[0009-0004-6973-3955]{Fangyuan Yu \begin{CJK*}{UTF8}{gbsn}(俞方远)\end{CJK*}}
\affiliation{Department of Astrophysical Sciences, Princeton University, 4 Ivy Lane, Princeton, NJ 08544, USA}
\email[show]{fy6204@princeton.edu}

\author[0000-0001-9222-4367]{Rixin Li (\begin{CJK*}{UTF8}{bkai}李日新\end{CJK*})}
\altaffiliation{51 Pegasi b Fellow}
\affiliation{Department of Astronomy, University of California, Berkeley, CA 94720, USA}
\affiliation{Department of Astronomy \& Astrophysics, University of California, San Diego, La Jolla, CA 92093-0424, USA}
\email[show]{rixin@ucsd.edu}

\author[0000-0002-1228-9820]{Eve J.~Lee}
\affiliation{Department of Astronomy \& Astrophysics, University of California, San Diego, La Jolla, CA 92093-0424, USA}
\email[show]{evelee@ucsd.edu}

\begin{abstract}
Pressure maxima outside planet-opened gaps can trap drifting dust, but global disk simulations show that these traps leak substantially. We test how strongly this leakage depends on the numerical scheme and on the dust-diffusion closure, using FARGO3D and Athena++ to simulate a planet of mass ratio $q \equiv M_p/M_\star = 3\times 10^{-4}$ embedded in a disk with $\alpha=10^{-2}$, over a range of grain Stokes number ${\rm St}=0.01$--$0.1$.
We find the two codes are consistent within a few percent for the ring mass, dust flux, and trapping efficiency. Like previous finding, we recover high level of leakage through the trap, passing through $\gtrsim$97\% of the inflowing supply by the end of the simulation (1500 periods) reaching a steady state (flux in = flux out) while maintaining the visibility of the rings.
We further find the leakage to be consistent within sub-percent whether dust diffusion is explicitly carrying momentum changes or not, demonstrating the robustness of leaky traps.
Physically, the leak is initially carried by diffusion across the ring's inner side. While the larger spiral-driven advection mostly cancels in the azimuthal average, it is able to carry the escaped dust on through the gap to the inner orbits.
Two-dimensional simulations overestimate the efficacy of dust trapping as they lose the vertical variance of the radial pressure gradient profile, which stays negative at the midplane---as large grains settle closely to the midplane, they are sensitive to the midplane pressure gradient which locally slows down the grains but never completely halts them.
\end{abstract}


\section{Introduction}\label{sec:intro}

Rings and gaps are the most common substructures in millimeter images of protoplanetary disks \citep{Andrews2018ApJL,Huang2018ApJL,Andrews2020ARAA}. The rings are usually interpreted as dust traps where solids pile up at gas pressure maxima \citep[e.g.,][]{Pinilla2012AAa,Pinilla2021AA}: grains drift toward higher pressure via aerodynamic drag \citep{Whipple1972fpp,Weidenschilling1977MNRAS}, and the finite width of the grains can be understood as a balance between the drag and the turbulent diffusion.
Using the drift-diffusion balance, \citet{Dullemond2018ApJL} and \citet{Rosotti2020MNRAS} analyzed select DSHARP targets with sharp rings to compute the ratio of the particle Stokes number St---the drag stopping time in units of local orbital time---and the turbulence parameter $\alpha$ which typically lie between St/$\alpha$$\sim$1 and 10, suggesting comparable strength of diffusion against drag.

There are multiple suggested drivers of the gas pressure maximum \citep[see, e.g.,][for their review]{Bae2023}, one of which is an embedded planet.
Torques from planets of sufficient mass can generate strong perturbation to carve out a gap whose outer edge manifests as local pressure bump \citep[e.g.,][]{Goldreich1980ApJ,Ogilvie2002MNRAS,Kley2012AA}, and numerical simulations have been used to infer the parameters of potential gap-opening planets in observed disks with gaps \citep[e.g.,][]{Dong2015ApJ,Zhang2018ApJL}---although only two systems (PDS 70, WISPIT 2) so far are verified to harbor embedded young planets \citep{Keppler18,VanCapelleveen25,Close2025}.
Because the ring sits between the planet and the outer disk, how efficiently the ring collects and traps the dust informs how much solid material reaches the planet and the inner disk \citep{Bitsch2019AA,Birnstiel2024ARAA}. The same principle is often used to define the pebble isolation mass, above which a planet is usually assumed to completely stop the inward drift of pebbles \citep{Lambrechts2014AAa,Bitsch2018AA,Fung2018ApJ}. In the solar system, a trap outside the young Jupiter is a common explanation for why carbonaceous and noncarbonaceous meteorites come from separate reservoirs (e.g., \citealt{Kruijer2017PNAS}, but see \citealt{Onyett2023Nature}, \citealt{Homma2024PASJ}). In exoplanetary systems, recent results are mixed, with some samples favoring structured disks to be more starved of volatiles in the inner disk \citep[e.g.,][]{Banzatti2023ApJL} or otherwise favoring effective trapping of dust \citep[e.g.,][]{Krijt2025ApJL} while others finding a weak or no correlation between inner volatile content and the incidence of rings \citep[e.g.,][]{Gasman2025AA}, finding signatures of water and dust grains inside a gap \citep[e.g.,][]{Sierra2025MNRAS,Perotti2023Nature}.

Numerical simulations have shown that the dust traps are not perfect. In two-dimensional models, the gap edge filters grains by size: large grains stay outside, while small ones follow the accreting gas through the gap \citep{Paardekooper2006AA,Zhu2012ApJ,Weber2018ApJ}. In local simulations, grains with ${\rm St}\lesssim0.1$ are advected out of a planet-driven ring within a few drift times \citep{Lee2022ApJ}. The dynamics of the dust is governed by ${\rm St}/\alpha$, which encodes the relative strength between drift, gas advection, and turbulent diffusion \citep[e.g.,][]{Zhu2012ApJ}.
Low St/$\alpha$ imply larger diffusion and/or fragmentation/smaller grains: the former will more easily diffuse dust out of a given trap \citep[e.g.,][]{Ataiee2018AA,Bitsch2018AA} while the latter is expected to filter out of the trap through stronger coupling to the gas motion \citep[e.g.,][]{Drazkowska2019ApJ,Stammler2023AA}.
Such leakage may sustain the inner disk in the PDS~70 system \citep{Pinilla2024AA}.

In three dimensions, gas falls into planet-carved gaps from high altitude \citep{Morbidelli2014Icarus,Fung2016ApJ}, and the gap edges stir the dust off the midplane \citep{Bi2021ApJ,Binkert2023MNRASa}. Some simulations find dust carried over the gap by this circulation or across it with gas flowing toward the planet \citep{Szulagyi2022ApJ,VanClepper2025ApJ}, while others find filtering as much as in two dimensions \citep{Petrovic2024MNRAS}. \citet{Huang2025ApJ}, hereafter H25, found in global two- and three-dimensional simulations that planet-induced traps leak even the large St=0.1 grains at a significantly higher level than previously reported, more so around lower-mass planets, in more turbulent disks, and in three dimensions than in two.

The substantial leakage found by H25 raises the question of how sensitive their result is to the details of adopted numerical methods. Whether a simulated trap leaks dust depends on the gas flow around the planet, the morphology of the pressure maximum, and on how the dust is advected and turbulently scattered, all of which can depend on the exact numerical treatment. Comparisons of planet--disk codes find gaps and wakes that agree broadly but not exactly \citep{deVal-Borro2006MNRAS,Kley2012AA,Bae2025ApJL}, and ZEUS-like schemes such as FARGO3D \citep{Benitez-Llambay2016ApJS} and unsplit Godunov schemes such as Athena++ \citep{Stone2020ApJS} can differ in three-dimensional details \citep{Ziampras2023MNRAS}.
None of these comparisons followed dust motion through a gap, so it is not known how the different numerical hydrodynamics solver may impact the level of dust leakage through a trap.

The two schemes also differ in how they treat physical diffusion.
FARGO3D adds a diffusive flux to the dust continuity equation alone \citep{Weber2019ApJ}. The flux term effectively moves mass without following the momentum that comes with it, which can break angular-momentum conservation and Galilean invariance \citep{Tominaga2019ApJ,Huang2022ApJS}. The dust module of Athena++ accounts for dust diffusion in the momentum equation explicitly \citep{Huang2022ApJS}, which is better motivated physically, and H25 used this form. Many global simulations of dust around planets use the continuity-only form \citep[e.g.,][]{Dong2017ApJ,Dong2018ApJ,Weber2019ApJ,Chametla2025AA}, yet we know of no study that tests whether the difference matters for dust crossing a planetary gap, in particular for strongly coupled grains (St $\ll$ 1).

In this paper, we aim to determine how much the varying numerical methods of hydrodynamics and diffusion bear on the dust-gas dynamics in and out of planet-driven pressure maxima.
We focus our attention on a marginal case for trapping found in H25 (their Model B) with the planet mass that is slightly superthermal and $\alpha = 0.01$, and rerun this scenario for varying St using both FARGO3D and Athena++. Our choice of marginal leakage is deliberate as we expect such a case to be most sensitive to the details of numerical schemes.
Specifically, we ask whether the two codes let the same amount of dust through and whether it matters that the diffusing dust also carries momentum. Since the planet-driven spiral moves far more dust locally than diffusion does, we also want to know how the dust gets out of the ring at all, and whether the stronger leakage that H25 found in 3D as opposed to 2D appears in both codes.

Our paper is organized as follows: Section~\ref{sec:method} describes the numerical setup and the flux diagnostics; Section~\ref{sec:results} compares the ring morphology and the trapping efficiency across different setups; and Section~\ref{sec:discussion} reexamines 2D vs.~3D before concluding.

\section{Numerical Methods}\label{sec:method}

We perform three-dimensional global gas--dust simulations with FARGO3D \citep{Benitez-Llambay2016ApJS,Benitez-Llambay2019ApJS}\footnote{The FARGO3D code and the setups of this paper are available at \url{https://github.com/Code-comparison-for-dust-dynamics/fargo3d}.} and the Athena++ multifluid module of \citet{Huang2022ApJS} \citep{Stone2020ApJS}\footnote{The Athena++ code and the setups of this paper are available at \url{https://github.com/Code-comparison-for-dust-dynamics/athena-df}.}, with some modifications which we describe below and are reflected in the referenced GitHub repositories. Gas is modeled as a viscous fluid and each dust species as a pressureless fluid, with aerodynamic drag and dust feedback included.

\subsection{Governing equations and dust diffusion}\label{subsec:equations}

We use spherical-polar coordinates $(r,\theta,\phi)$, with cylindrical radius $R=r\sin\theta$ and height $z=r\cos\theta$. FARGO3D runs in a star-centered frame corotating with the planet and Athena++ in a non-rotating one; we checked that the choice of frame does not change our results. The equations and initial velocities below are written in the non-rotating, star-centered frame.

Both codes solve the gas continuity equation
\begin{equation}
\frac{\pt \rho_{\tx{g}}}{\pt t}+\nabla\cdot\left(\rho_{\tx{g}}\mbs{v}_{\tx{g}}\right)=0,
\label{eq:gas_con}
\end{equation}
and the momentum equation
\begin{equation}
\begin{aligned}
&\frac{\pt \left(\rho_{\tx{g}}\mbs{v}_{\tx{g}}\right)}{\pt t} +\nabla\cdot\left(\rho_{\tx{g}}\mbs{v}_{\tx{g}}\mbs{v}_{\tx{g}}+P_{\tx{g}}\mathsf{I}+\mbs{\Pi}_{\nu}\right) \\
&=-\rho_{\tx{g}}\nabla\Phi+\rho_{\tx{d}}\frac{\mbs{v}_{\tx{d}}-\mbs{v}_{\tx{g}}}{t_s}.
\end{aligned}
\label{eq:gas_mom}
\end{equation}
Here $\rho_{\rm g}$, $P_{\rm g}$, and $\mbs{v}_{\rm g}$ are the gas density, pressure, and velocity, and $\rho_{\rm d}$ and $\mbs{v}_{\rm d}$ the dust density and advective velocity, $\mathsf{I}$ is the identity tensor, the potential $\Phi=\Phi_*+\Phi_{\rm p}$ includes the stellar, planetary, and indirect parts (see Equation~(\ref{eq:planet_potential})), and $t_s$ is the dust stopping time. The final term is the feedback of the dust on the gas through drag.

The gas follows an ideal equation of state with adiabatic index $\gamma=1.4$, and its internal energy density $e=P_{\rm g}/(\gamma-1)$ obeys
\begin{equation}
\frac{\pt e}{\pt t}+\nabla\cdot\left(e\mbs{v}_{\tx{g}}\right)=-P_{\tx{g}}\nabla\cdot\mbs{v}_{\tx{g}}+\mca{Q}-\left(e-e_{\rm init}\right)\frac{\Omega_{\rm K}}{\beta},
\label{eq:gas_erg}
\end{equation}
where the last term relaxes the gas temperature toward its initial profile, $e_{\rm init}=\rho_{\rm g}c_{\rm s,init}^2/(\gamma-1)$ (Equation~(\ref{eq:cs_init})), on a timescale $\beta/\Omega_{\rm K}$ with $\beta=1$.
The dissipative heating $\mca{Q}$ differs between the codes,\footnote{Athena++ evolves the total energy in conservative form, which gives $\mca{Q}=-\Pi_{\nu,ij}\,\pt v_{{\rm g},i}/\pt x_j+\rho_{\tx{d}}|\mbs{v}_{\tx{d}}-\mbs{v}_{\tx{g}}|^2/t_s$, the viscous and frictional dissipation, whereas in FARGO3D $\mca{Q}$ contains only the artificial-viscosity heating at shocks.}
but with $\beta=1$, the gas temperature stays close to its initial profile in either case.

The viscous stress tensor is
\begin{equation}
\Pi_{\nu,ij}=-\rho_{\tx{g}}\nu_{\tx{g}}\left(\frac{\pt v_{{\rm g},i}}{\pt x_j}+\frac{\pt v_{{\rm g},j}}{\pt x_i}-\frac{2}{3}\delta_{ij}\nabla\cdot\mbs{v}_{\tx{g}}\right),
\label{eq:viscous_stress}
\end{equation}
where $\nu_{\rm g}$ is the kinematic viscosity. We adopt an $\alpha$-viscosity prescription with $\alpha=10^{-2}$, using the adiabatic sound speed $c_{\rm s}^2=\gamma P_{\rm g}/\rho_{\rm g}$
. The gas viscosity and dust diffusivity are then
\begin{equation}
\nu_{\rm g}=\frac{\alpha c_{\rm s}^2}{\Omega_{\rm K}}, \qquad
D_{\rm d}=\frac{\nu_{\rm g}}{1+\mathrm{St}^2},
\label{eq:transport_coefficients}
\end{equation}
with the dust Stokes number $\mathrm{St}=t_s\Omega_{\rm K}$ where $\Omega_{\rm K}$ is the Keplerian orbital frequency.

Each dust species obeys the continuity equation
\begin{equation}
\frac{\pt \rho_{\tx{d}}}{\pt t}+\nabla\cdot\left(\rho_{\tx{d}}\mbs{v}_{\tx{d}}+\mbs{\mathscr{F}}_{\tx{dif}}\right)=0,
\label{eq:dust_con}
\end{equation}
where $\mbs{\mathscr{F}}_{\rm dif}$ is the diffusive mass flux:
\begin{equation}
\mbs{\mathscr{F}}_{\tx{dif}}=-\rho_{\tx{tot}}D_{\tx{d}}\nabla C,
\label{eq:dust_diff_flux_tot}
\end{equation}
where $C$ is the dust concentration, defined as the mass fraction of dust in the gas--dust mixture,
\begin{equation}
C\equiv\frac{\rho_{\tx{d}}}{\rho_{\tx{tot}}},\qquad \rho_{\tx{tot}}\equiv\rho_{\tx{g}}+\rho_{\tx{d}}.
\label{eq:dust_concentration}
\end{equation}

We note that our definition of $C$ differs from that of \citet{Huang2022ApJS} and H25 who used $-\rho_g D_d \nabla(\rho_d/\rho_g)$ as the diffusive mass flux. Our updated definition is motivated by our expectation that the diffusive turbulent mixing affects the gas-dust mixture as a whole. The dust-to-gas ratio stays well below unity in our simulations with diffusion, so there is no significant numerical difference between the two choices.

The exact ways in which diffusion is treated in the two codes are different albeit using the same mass flux.
FARGO3D follows the continuity-only implementation of \citet[][their Appendix~A]{Weber2019ApJ}, whereby the diffusion step changes {\it the density at fixed dust velocity}. In other words, the dust momentum equation of FARGO3D is effectively
\begin{equation}
\begin{aligned}
&\frac{\pt(\rho_{\rm d}\mbs{v}_{\rm d})}{\pt t}+\nabla\cdot\left(\rho_{\rm d}\mbs{v}_{\rm d}\mbs{v}_{\rm d}\right) \\
&=-\rho_{\rm d}\nabla\Phi+\rho_{\rm d}\frac{\mbs{v}_{\rm g}-\mbs{v}_{\rm d}}{t_s}-\mbs{v}_{\rm d}\nabla\cdot\mbs{\mathscr{F}}_{\rm dif}.
\end{aligned}
\label{eq:dust_mom_cont}
\end{equation}
The last term accounts for the momentum of mass added or removed at the local velocity, which remains unchanged during diffusion in FARGO3D. Athena++ also offers a continuity-only mode, in which the dust momentum equation remains unchanged instead.

The canonical form of Athena++ takes the following with the diffusive velocity defined as:
\begin{equation}
\mbs{\mathscr{F}}_{\rm dif}\equiv\rho_{\rm d}\mbs{v}_{\rm d,dif},
\label{eq:diff_velocity}
\end{equation}
so that the dust momentum obeys
\begin{equation}
\begin{aligned}
&\frac{\pt}{\pt t}\left[\rho_{\rm d}\left(\mbs{v}_{\rm d}+\mbs{v}_{\rm d,dif}\right)\right]+\nabla\cdot\left(\rho_{\rm d}\mbs{v}_{\rm d}\mbs{v}_{\rm d}+\mbs{\Pi}_{\rm dif}\right) \\
&=-\rho_{\rm d}\nabla\Phi+\rho_{\rm d}\frac{\mbs{v}_{\rm g}-\mbs{v}_{\rm d}}{t_s},
\end{aligned}
\label{eq:dust_mom_athena}
\end{equation}
with the diffusive momentum-flux tensor
\begin{equation}
\Pi_{\tx{dif},ij}=v_{\tx{d},j}\mathscr{F}_{\tx{dif},i}+v_{\tx{d},i}\mathscr{F}_{\tx{dif},j}.
\label{eq:momflx}
\end{equation}
This is the Galilean-invariant closure of \citet{Huang2022ApJS}. We further modified the coupling between the explicit update and the implicit drag step in Athena++ to properly capture the physics reflected in the above equations (see Appendix~\ref{app:momdiff} for the details of our implementation and tests).

\subsection{Numerical setup and simulation suite}\label{subsec:setup}

The fiducial planet--disk configuration follows Model~B of H25, but with slight change of the definition of some parameters. We choose Model B because it is close to a marginally leaky case, so the leak of dust through the pressure bump is expected to be more sensitive to the numerical scheme and to the closure. We detail the setup below.

A planet with mass ratio $q=M_{\rm p}/M_\star=3\times10^{-4}$ moves on a fixed circular orbit at $R_{\rm p}$. We adopt disk aspect ratio $h(R)=h_{\rm p}(R/R_{\rm p})^f$, where $h_{\rm p}=0.05$ and $f=0.25$. With
\begin{equation}
P=\frac{2\pi}{\Omega_{\rm p}}, \qquad \Omega_{\rm p}=\left(\frac{GM_\star}{R_{\rm p}^3}\right)^{1/2},
\label{eq:units}
\end{equation}
the planet mass is $2.4M_{\rm th}$, where $M_{\rm th}=h_{\rm p}^3M_\star$ is the thermal mass, and times are quoted in units of $P$, with $GM_\star=R_{\rm p}=1$. Each simulation contains one dust species with a fixed Stokes number, ${\rm St}=0.01$, $0.0316$, or $0.1$, so that $t_s={\rm St}/\Omega_{\rm K}$ varies with radius.

The stellar potential is $\Phi_*=-GM_\star/r$, and the softened planetary potential and the indirect potential are
\begin{equation}
\Phi_{\rm p}=-\frac{GM_{\rm p}}{\left(|\mbs{x}-\mbs{x}_{\rm p}|^2+r_{\rm s}^2\right)^{1/2}}+\frac{GM_{\rm p}\,\mbs{x}\cdot\mbs{x}_{\rm p}}{R_{\rm p}^3},
\label{eq:planet_potential}
\end{equation}
where $\mbs{x}_{\rm p}$ is the planet position and $r_{\rm s}=0.6r_{\rm Hill}$ is the softening length, with $r_{\rm Hill}=R_{\rm p}(q/3)^{1/3}$ the Hill radius.

FARGO3D uses a ZEUS-like staggered-grid scheme with cell-centered density and internal energy, face-centered velocities, split source and transport steps, and directionally split advection. Shocks are captured with von Neumann--Richtmyer artificial viscosity \citep{Benitez-Llambay2016ApJS}. Athena++ uses a cell-centered, unsplit finite-volume Godunov method with piecewise-linear reconstruction, the HLLC Riemann solver, and the second-order VL2 integrator \citep{Stone2020ApJS}. Both FARGO3D and Athena++ use orbital advection \citep{Masset2000AAS}; in Athena++, the orbital advection and the mesh refinement conserve angular momentum (see Appendix~\ref{app:cam}).

The computational domain spans $0.3\leq r/R_{\rm p}\leq2.3$, $|\theta-\pi/2|\leq0.25$, and the full $2\pi$ in azimuth. FARGO3D uses a uniform grid of $N_r\times N_\theta\times N_\phi=256\times128\times768$. Athena++ uses a root grid of $64\times32\times192$ with a radial cell-width ratio of $1.002$ and two levels of static mesh refinement, the level-2 region covering $0.78\leq r/R_{\rm p}\leq1.52$ and $|\theta-\pi/2|\leq0.125$ at all azimuths (see Appendix~A of H25 for the mesh structure). The finest Athena++ level has the same effective resolution as the FARGO3D grid. Both codes use periodic azimuthal boundaries and damp the gas toward its initial state in buffer zones near the inner and outer radial edges.

Following \citet{Nelson2013MNRAS}, we initialize the gas in vertical hydrostatic equilibrium with gas volumetric density
\begin{equation}
\begin{aligned}
&\rho_{\tx{g,init}}(R,z) \\
&=\rho_0\left(\frac{R}{R_{\rm p}}\right)^{-9/4} \exp\!\left[ \frac{GM_\star}{c_{\tx{s,init}}^2(R)} \left( \frac{1}{\sqrt{R^2+z^2}}-\frac{1}{R} \right) \right],
\end{aligned}
\label{eq:rho_init}
\end{equation}
and initial isothermal sound speed (squared)
\begin{equation}
c_{\tx{s,init}}^2(R)=c_{\tx{s,0}}^2\left(\frac{R}{R_{\rm p}}\right)^{-1/2}, \qquad c_{\tx{s,0}}=0.05.
\label{eq:cs_init}
\end{equation}
We set $\rho_0=1$, which gives an initial gas surface density that falls off as $R^{-1}$.
Defining the Keplerian velocity and gas scale height
\begin{equation}
v_{\rm K}=R\Omega_{\rm K}, \qquad H_{\rm g}=\frac{c_{\rm s,init}}{\Omega_{\rm K}},
\end{equation}
so that $H_{\rm g}/R=h(R)$, the initial gas velocities are
\begin{align}
v_{{\rm g},R,{\rm init}}&=-\frac{3\alpha\gamma c_{\rm s,init}H_{\rm g}}{2R}, \\
v_{{\rm g},\phi,{\rm init}}&=v_{\rm K} \left[ \frac{1}{2} -\frac{11}{4}\left(\frac{H_{\rm g}}{R}\right)^2 +\frac{R}{2\sqrt{R^2+z^2}} \right]^{1/2}, \\
v_{{\rm g},z,{\rm init}}&=0.
\end{align}

We evolve the gas for $100P$ to first establish the gas gap at the orbit of the planet and the pressure maximum outside it before releasing the dust (see Figure~\ref{fig:boundary_def}). At $t=100P$, we set $\rho_{\rm d}=\epsilon_{\rm init}\rho_{\rm g}$ with the dust-to-gas ratio $\epsilon_{\rm init}=0.01$ over the entire simulation domain and give the dust the Nakagawa--Sekiya--Hayashi drift velocities \citep{Nakagawa1986Icarus},
\begin{align}
v_{{\rm d},R}&=\frac{2\eta v_{\rm K}} {\mathrm{St}+(1+\epsilon_{\rm init})^2\mathrm{St}^{-1}}, \\
v_{{\rm d},\phi}&= \left[ 1+\frac{(1+\epsilon_{\rm init})\eta} {(1+\epsilon_{\rm init})^2+\mathrm{St}^2} \right]v_{\rm K}, \\
v_{{\rm d},z}&=0,
\end{align}
where $\eta$ is the pressure-support parameter:
\begin{equation}
\eta=\frac{1}{2}\left(\frac{H_{\rm g}}{R}\right)^2 \frac{d\ln P_{\rm g}}{d\ln R}.
\label{eq:eta}
\end{equation}
Dust evolution, dust feedback, and the selected diffusion terms are switched on at the release of dust, and all simulations are evolved to $1500P$.

In order to directly test the different prescriptions of dust diffusion, we compare five sets of calculations, summarized in Table~\ref{tab:Models}, whereby ``Scalar diffusion'' corresponds to the inclusion of diffusion term in the continuity equation only, and ``Diffusive momentum'' to the additional inclusion of explicit diffusion term in the momentum equation.
For example, comparing FARGO3D and Athena++ under \texttt{ContDiff} isolates the differences between the numerical schemes other than diffusion prescription. The \texttt{NoDiff} controls keep the gas viscosity but set $D_{\rm d}=0$, so that comparing diffusive runs against \texttt{NoDiff} clarifies what the explicit diffusion does in each code. Finally, comparing the Athena++ \texttt{Canonical} and \texttt{ContDiff} runs will show the effect of direct inclusion of diffusion in the momentum equation.

\begin{table*}
\centering
\begin{normalsize}
\caption{Code-comparison suite for $q=3\times10^{-4}$, $h_{\rm p}=0.05$, $\alpha=10^{-2}$, and $\beta=1$. Every row is run at all three Stokes numbers. \texttt{ContDiff} adds the diffusive flux to the dust continuity equation only (Equation~(\ref{eq:dust_mom_cont})), \texttt{Canonical} also carries the momentum of the diffusing dust (Equation~(\ref{eq:dust_mom_athena})), and \texttt{NoDiff} sets $D_{\rm d}=0$.}
\begin{tabular}{llcc}
\toprule
Code & Diffusion treatment & Scalar diffusion & Diffusive momentum \\
\midrule
FARGO3D & \texttt{ContDiff} & Yes & No \\
FARGO3D & \texttt{NoDiff} & No & No \\
Athena++ & \texttt{Canonical} & Yes & Yes \\
Athena++ & \texttt{ContDiff} & Yes & No \\
Athena++ & \texttt{NoDiff} & No & No \\
\bottomrule
\end{tabular}
\label{tab:Models}
\end{normalsize}
\end{table*}

\subsection{Gas pressure structure and trap boundaries}\label{subsec:diagnostics}

We define gas and dust surface densities on cylinders,
\begin{equation}
\Sigma_x(R,\phi)=\int_{z_{\min}(R)}^{z_{\max}(R)}\rho_x(R,z,\phi)\,dz,\quad x\in\{\mathrm{g},\mathrm{d}\}.
\label{eq:surface_density_Rz}
\end{equation}
Here $z_{\min}(R)$ and $z_{\max}(R)$ are the vertical limits of the domain at that cylindrical radius. We write the initial gas column as $\Sigma_{\rm g,0}(R)$.

Before taking the azimuthal mean, we exclude a wedge around the planet with an arc half-width of $2r_{\rm Hill}$, as in H25, so that circumplanetary material stays out of the averages,
\begin{equation}
\left|\operatorname{wrap}(\phi-\phi_{\rm p})\right| < \frac{2r_{\rm Hill}}{R_{\rm p}},
\label{eq:planet_mask}
\end{equation}
where $\phi_{\rm p}$ is the planet azimuth and $\operatorname{wrap}$ maps the angular separation to $[-\pi,\pi)$.

We characterize the radial pressure structure with the vertically integrated proxy
\begin{equation}
\Pi_\Sigma(R)\equiv \left\langle \Sigma_{\rm g}(R,\phi)\right\rangle_\phi c_{\rm s,init}^2(R),
\label{eq:pressure_proxy}
\end{equation}
using the prescribed temperature profile in Equation~(\ref{eq:cs_init}). Its logarithmic gradient is
\begin{equation}
\mca{G}(R)\equiv\frac{d\ln\Pi_\Sigma}{d\ln R}.
\label{eq:pressure_gradient}
\end{equation}

We locate the inner trap boundary, $R_{\rm in}$, where $\mca{G}$ first becomes positive outside the planet's orbit, so that the column pressure gradient points outward between $R_{\rm in}$ and the maximum of $\Pi_\Sigma$. The outer boundary, $R_{\rm out}$, is where $\mca{G}$ first falls to $-1.35$ beyond its maximum. This outer boundary is chosen such that the dust outside the pressure maximum drifts steadily inward, and measuring the dust flux through $R_{\rm out}$ tracks the incoming supply. Beyond the bump, $\mca{G}$ returns to its initial value of $-1.5$ only slowly, so we place $R_{\rm out}$ where it has recovered to $90\%$ of that value. In FARGO3D, a threshold of $\mca{G}\leq-1.5$ or a fixed $R_{\rm out}=1.5R_{\rm p}$ changes the inferred supply by only about $1\%$ (Appendix~\ref{app:outer_boundary}).

\begin{figure}
  \centering
  \includegraphics[width=\linewidth]{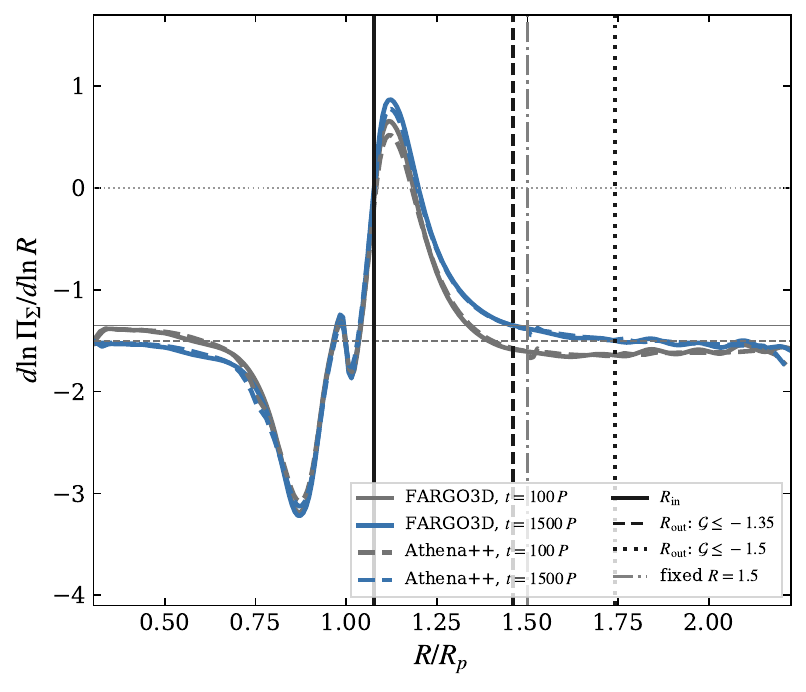}
  \caption{Logarithmic pressure gradient $\mca{G}$ for ${\rm St}=0.1$ with continuity-only diffusion. Solid curves denote FARGO3D and dashed curves Athena++; gray and blue denote $100P$ and $1500P$, respectively. Vertical lines mark the inner boundary of the bump at 1500$P$ in FARGO3D
  and three outer-boundary choices: $\mca{G}\leq-1.35$, $\mca{G}\leq-1.5$, and fixed $R=1.5R_{\rm p}$ for reference. \label{fig:boundary_def}}
\end{figure}

Figure~\ref{fig:boundary_def} compares $\mca{G}$ for the ${\rm St}=0.1$ runs. Outside the gap, the positive maximum is $\sim12\%$ higher in FARGO3D and up to $20\%$ higher at the smaller Stokes numbers, both at 1500$P$. This difference is already present at dust release, when it is larger ($\sim$27\%). We attribute it to the numerical details of the two codes and take each code's gas structure as given. Comparable inter-code variations have appeared in planet--disk benchmarks \citep{deVal-Borro2006MNRAS,Bae2025ApJL}.
The maximum of $\mca{G}$ grows by a similar amount between $100P$ and $1500P$ in both codes, without an appreciable shift in radius. The evolution in $\mca{G}$ may be from dust feedback (Section~\ref{subsec:trapstrength}).

The gas surface-density gaps are similar despite the aforementioned difference in pressure gradient. For \texttt{ContDiff}, both have $\Sigma_{\rm g}/\Sigma_{\rm g,0}\approx0.7$ at the gap floor, to within $1\%$ of each other (middle row of Figure~\ref{fig:surface_density}), but Athena++ has a weaker pressure gradient on the outer gap edge, which slows down the aerodynamic drift.

At $1500P$, both codes give $R_{\rm in}\approx1.08R_{\rm p}$ and $R_{\rm out}\approx1.44$--$1.46R_{\rm p}$.

\subsection{Dust fluxes and trapping efficiency}\label{subsec:diffusion_tests}

To see how much of the dust that reaches a ring stays there, we follow the total radial flux through a spherical shell,
\begin{equation}
\begin{aligned}
\dot M_{\rm d}(r) &= \int \left( \rho_{\rm d}v_{{\rm d},r} + \mathscr{F}_{{\rm dif},r} \right) r^2\sin\theta\,d\theta\,d\phi \\
&\equiv \dot M_{\rm adv}(r)+\dot M_{\rm diff}(r),
\end{aligned}
\label{eq:total_dust_flux}
\end{equation}
taking positive $\dot M_{\rm d}$ to be outward.

Evaluated at the trap boundaries of Section~\ref{subsec:diagnostics}, the inward leakage and supply to the ring are
\begin{equation}
\dot M_{\rm leak} = -\dot M_{\rm d}(R_{\rm in}), \qquad \dot M_{\rm supply} = -\dot M_{\rm d}(R_{\rm out}),
\label{eq:leak_supply_def}
\end{equation}
and the instantaneous trapping efficiency is
\begin{equation}
\epsilon_{\rm flux} = 1- \frac{\dot M_{\rm leak}}{\dot M_{\rm supply}}.
\label{eq:epsilon_flux}
\end{equation}
For inward supply, $\epsilon_{\rm flux}=1$ indicates no leakage, whereas $\epsilon_{\rm flux}=0$ indicates a steady state where  the leakage matches the supply. We also calculate the efficiency from the advective flux alone, to see how much diffusion contributes.
The $\epsilon_{\rm flux}$ can fall outside the range of 0 to 1 because the dust continuity equation (Equation~(\ref{eq:dust_con})) also moves an already-existing dust mass (i.e., the dust that was emplaced at 100$P$ within the location of the pressure bump) by diffusion.

The net flux at $R_{\rm in}$ is a small remainder of much larger advective flux both inward and outward (Section~\ref{subsec:throughflow}), so Equation~(\ref{eq:epsilon_flux}) depends on how precisely that flux is evaluated. Our main measure instead follows from the dust mass budget of the trap. For the dust mass $M_{\rm ring}$ between $R_{\rm in}$ and $R_{\rm out}$, mass conservation gives $dM_{\rm ring}/dt=\dot M_{\rm supply}-\dot M_{\rm leak}$. Between two snapshots a time $\Delta t$ apart, the same efficiency is then
\begin{equation}
\epsilon_M=\frac{\Delta M_{\rm ring}}{\dot M_{\rm supply}\,\Delta t}.
\label{eq:epsilon_budget}
\end{equation}
We hold the boundaries at their mean position over each pair of snapshots and average $\dot M_{\rm supply}$ over the pair. Because the leakage follows from the change in mass, the small net flux at $R_{\rm in}$ never enters $\epsilon_M$.
A negative $\epsilon_M$ means that the trap loses dust, and values above unity mean that it gains dust faster than it is supplied. Our $\epsilon_{\rm flux}$ is the same flux trapping ratio of H25. Their mass trapping ratio instead integrates the fluxes at both edges from early times, so it is cumulative, whereas $\epsilon_M$ follows the ring mass between snapshots.

We evaluate the mass flux from each saved snapshot with the cell-face fluxes that the codes use to update the dust density. Both codes write the diffusive flux at a radial face at an $i$-th cell as
\begin{equation}
\mathscr{F}_{{\rm dif},r,i+1/2} = -\rho_{{\rm tot},i+1/2}D_{{\rm d},i+1/2} \frac{C_{i+1}-C_i}{r_{i+1}-r_i},
\label{eq:fargo_face_flux}
\end{equation}
with the diffusivity of Equation~(\ref{eq:transport_coefficients}) and with density and diffusivity interpolated to the face as updated in each code. The advective flux takes the upwind interface density from the reconstruction in each code. Athena++ uses the archived advective dust velocity, which is explicitly separate from the diffusive momentum $\rho_{\rm d}\mbs{v}_{\rm d,dif}$.

These fluxes give $|\epsilon_{\rm flux}-\epsilon_M|\leq0.005$ at late times in the diffusive runs of both codes. The difference is larger without diffusion where the rings have sharp edges, and the small net flux at $R_{\rm in}$ changes noticeably with the details of the reconstruction.

\section{Results}\label{sec:results}

\subsection{Dust rings and inner disks}\label{subsec:trapstrength}

\begin{figure*}[t]
  \centering
  \includegraphics[width=\linewidth]{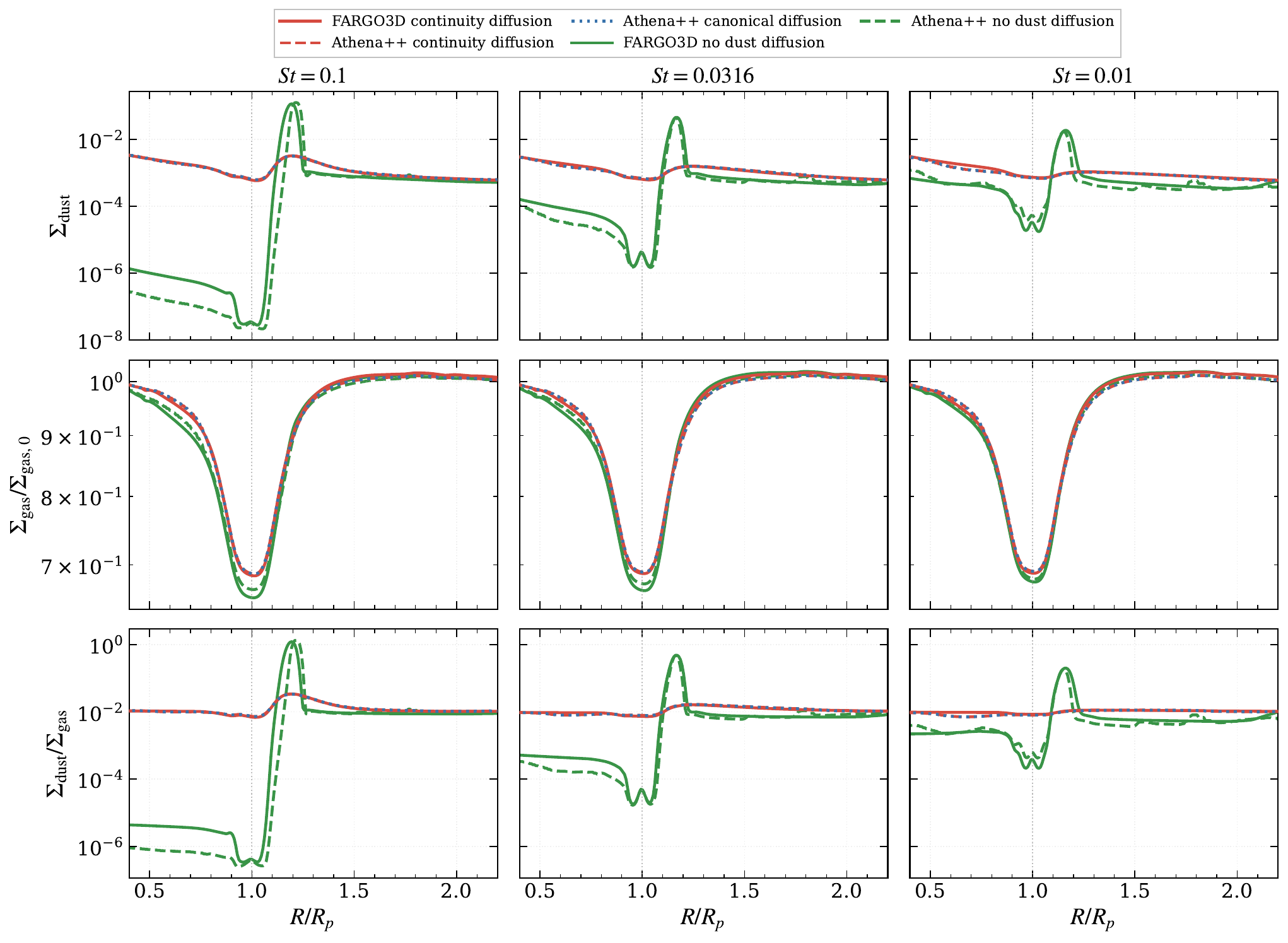}
  \caption{Radial profiles at $1500P$ for ${\rm St}=0.1$, $0.0316$, and $0.01$ (left to right columns). From top to bottom, the rows show dust surface density profile ($\Sigma_{\rm d}$), normalized gas surface density profile ($\Sigma_{\rm g}/\Sigma_{\rm g,0}$), and the column dust-to-gas ratio ($\Sigma_{\rm d}/\Sigma_{\rm g}$). Solid and dashed curves denote FARGO3D and Athena++ respectively while red, blue, and green denote \texttt{ContDiff}, \texttt{Canonical}, and \texttt{NoDiff}, respectively. The \texttt{Canonical} runs exist only in Athena++ and are drawn as blue dotted curves on top; they coincide with the red dashed Athena++ \texttt{ContDiff} curves. Profiles exclude the planet wedge of Equation~(\ref{eq:planet_mask}). The dotted line marks the planetary orbit. \label{fig:surface_density}}
\end{figure*}

\begin{figure*}[t]
  \centering
  \includegraphics[width=\linewidth]{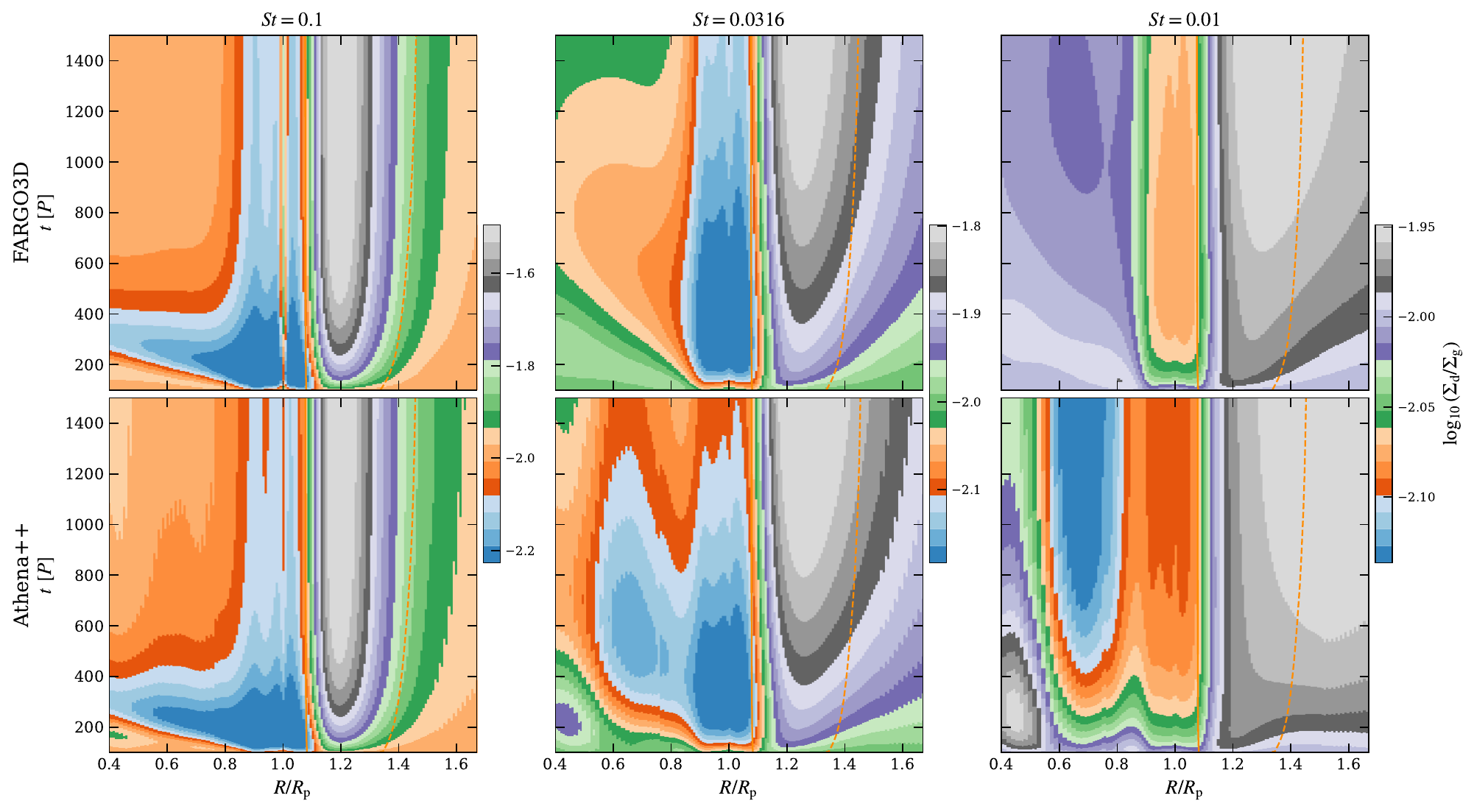}
  \caption{Space--time evolution of $\log_{10}(\langle\Sigma_{\rm d}\rangle_\phi/\langle\Sigma_{\rm g}\rangle_\phi)$ in the \texttt{ContDiff} runs: FARGO3D above and Athena++ below, with ${\rm St}=0.1$, $0.0316$, and $0.01$ from left to right. Orange solid and dashed curves mark $R_{\rm in}$ and $R_{\rm out}$. The two codes share the color range in each column. We see sharper and narrower dust ring for larger St. At lower St, we see the ring noticeably widens over time. \label{fig:dustgas_rt}}
\end{figure*}

In Figure~\ref{fig:surface_density}, we compare the dust and gas surface density radial profiles between the different diffusion schemes.
The \texttt{ContDiff} runs of FARGO3D and Athena++ produce dust rings at nearly the same radius and of comparable width.
Their peak dust-to-gas ratios decline from $\sim0.03$ at ${\rm St}=0.1$ to $\sim0.01$ at ${\rm St}=0.01$, because over this range $D_{\rm d}$ changes little ($1+{\rm St}^2\simeq1$) while the radial drift becomes slower for lower St, producing less concentration of smaller grains within the pressure bump.

For a Gaussian pressure bump with width $w_{\rm p}$, drift--diffusion equilibrium predicts $w_{\rm d}\simeq w_{\rm p}[\alpha_D/(\alpha_D+{\rm St})]^{1/2}$ \citep{Dullemond2018ApJL}, where
\begin{equation}
\qquad \alpha_D=\frac{\gamma\alpha}{1+{\rm St}^2}.
\end{equation}
At ${\rm St}=0.1$, $\alpha_D/{\rm St}\sim0.1$, and the simulated ring widths are consistent with this estimate. At lower ${\rm St}$, St approaches $\alpha_{\rm D}$ given our choice of fixing $\alpha = 0.01$. We find the expected $w_{\rm d} \sim w_{\rm p}$,
and the dust enhancement then covers the whole bump and extends beyond it, until at ${\rm St}=0.01$ the inner disk holds about as much dust as the ring. Given that the weakening and erasure of sharp dust rings at St below 0.1 in our simulations is driven by our choice of large $\alpha$, our findings do not contradict the results of \citet{Lee2024ApJL} and \citet{Wu26} who found the sharp dust rings seen in nearby protoplanetary disks are consistent with low St $\sim 10^{-4}$--10$^{-2}$ and $\alpha \sim 10^{-5}$--10$^{-2}$. The important controlling parameter of the sharpness of the dust ring is the ratio St/$\alpha_D$.

\begin{figure*}[t]
  \centering
  \includegraphics[width=0.9\linewidth]{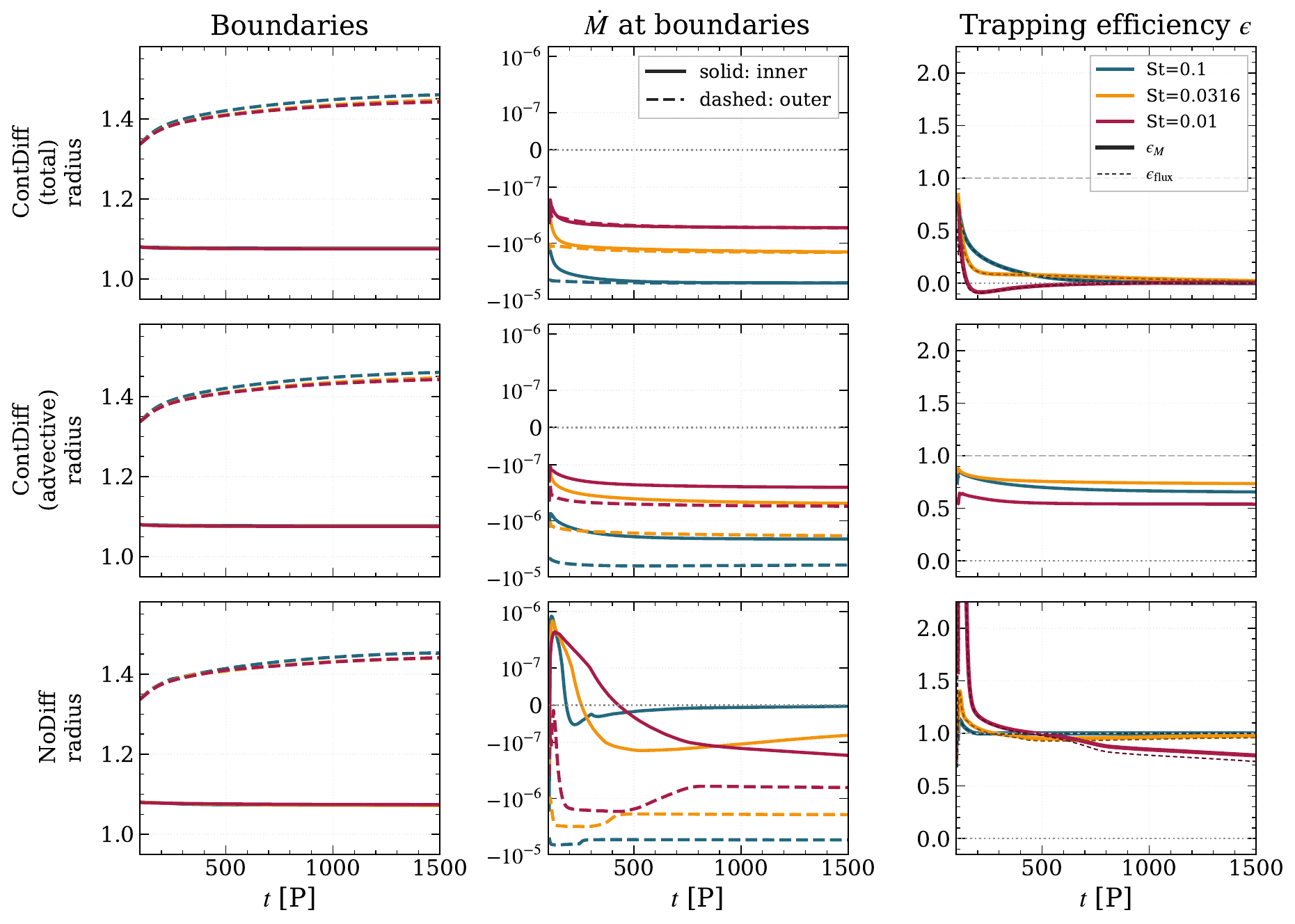}
  \caption{FARGO3D boundary radii, signed mass flux at the boundaries (negative is inward), and trapping efficiency. From top to bottom, the rows show \texttt{ContDiff} with both advection and diffusion, the same runs with advection alone, and the \texttt{NoDiff} controls. In the left and middle columns, solid and dashed lines denote the inner and outer boundaries. For all panels, colors represent different Stokes numbers. In the right column, thick lines show $\epsilon_M$ and thin dashed lines $\epsilon_{\rm flux}$, which lie on the thick lines in the diffusive runs; the advection-only runs (middle row) shows $\epsilon_{\rm flux}$ from the advective flux alone. In the realistic case of including both diffusion and advection, the dust rings reach a near steady state by 1500$P$ reaching trapping efficiencies of zero. The significantly higher efficiencies when only advection is taken into account suggests that the leakage is primarily driven by diffusion. \label{fig:difftest}}
\end{figure*}

\begin{figure*}[t]
  \centering
  \includegraphics[width=0.85\linewidth]{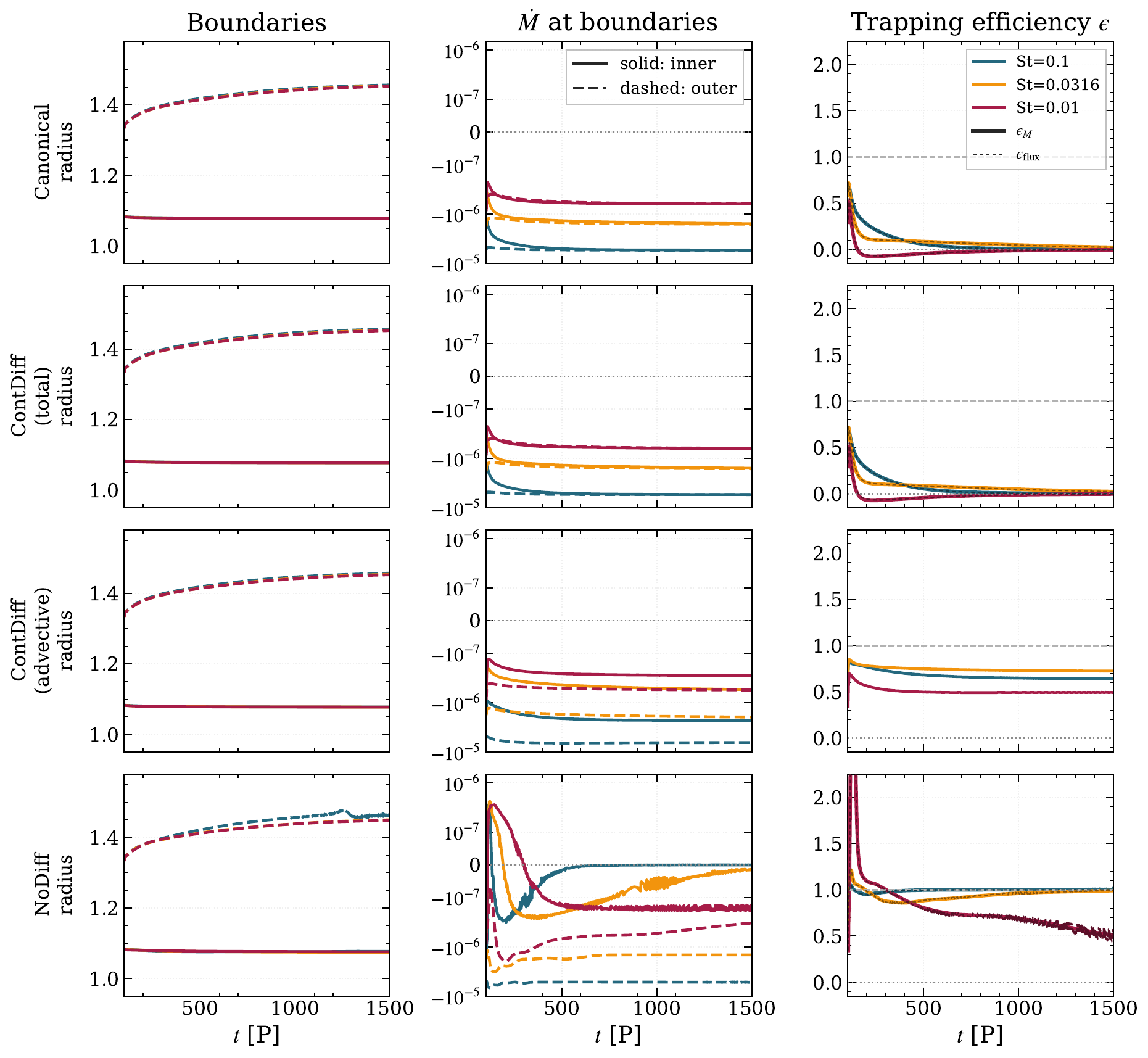}
  \caption{As Figure~\ref{fig:difftest}, for Athena++. From top to bottom, the rows show the \texttt{Canonical} runs, the \texttt{ContDiff} runs with the total flux, the same \texttt{ContDiff} runs with advection alone, and the \texttt{NoDiff} controls. We observe similar values of trapping efficiencies as that of FARGO3D runs and good agreemnt between the \texttt{Canonical} and \texttt{ContDiff} runs. \label{fig:MoB_DiffTest_epsFlux}}
\end{figure*}

In the \texttt{NoDiff} controls, both codes develop narrower, higher-contrast dust rings and strongly dust-depleted inner disks (green curves in Figure~\ref{fig:surface_density}). For ${\rm St}=0.1$, some dust remains near the planetary orbit, with a larger residual in FARGO3D that we come back to with the other \texttt{NoDiff} results in Section~\ref{subsec:nodiff_results}.
Without diffusion to smooth out any perturbation, both the peak (the dust ring) and the gap in the dust surface density are significantly amplified, leading to sharp increase in dust density inward of the planet's orbit and the sharp decrease in dust density outward of the dust ring.
Removing diffusion also produces slightly but not drastically deeper gas gaps. With diffusion, dust can flow through the gap into the inner disk and, as it drifts inward, potentially push the gas there outward through dust back-reaction, reducing gas depletion within the gap \citep{Drazkowska2019ApJ,Yang2020MNRAS}. The gaps deepen less at lower ${\rm St}$, where the dust enhancement is weaker.

We note that even in presence of diffusion, there is a slight enhancement in dust density near
$R\simeq0.8$--$0.9R_{\rm p}$, which also sits near the minimum of $\mca{G}$. Inside this radius the pressure gradient weakens, and the radial drift weakens with it (Equation~(\ref{eq:eta})), leading to a traffic jam.
The enhancement is much more pronounced in the \texttt{NoDiff} runs, as there is no diffusion to smooth out the local dust concentration.

\subsection{Through-flow and the escape route of the dust}\label{subsec:throughflow}

Following dust release at $100P$, an outer ring forms in each code, growing rapidly at first and then more gradually (Figure~\ref{fig:dustgas_rt}). The dust-to-gas ratio remains lowest near the planet, but the inner disk never empties.
Over time, the lower St runs show widening of the rings toward the outer disk whereas the sharp ring-like structure is maintained until 1500$P$ for St=0.1.
In all cases, the enhancement near $0.8R_{\rm p}$ persists beyond the initial accumulation phase, which fits the picture of traffic jam described above.

When evaluating the trapping efficiencies, we find that by $1500P$, the rings in both codes pass through nearly all the dust supplied from the outer disk to the inner disk (see Figure~\ref{fig:difftest}, top row, and Figure~\ref{fig:MoB_DiffTest_epsFlux}, first and second rows). The reason why the dust ring still appears as a locally concentrated feature in spite of near-zero trapping efficiency is because such a concentration is established by the dust that was already there and/or arrived early,  before the leak caught up with the supply. The inward mass flux at the two trap boundaries approach each other over time, with $\epsilon_M$ falling below $0.2$ within roughly two hundred orbits of dust release. By $1500P$ the two codes differ in $\epsilon_M$ by at most $0.01$. Since a saturated ring leaks its whole supply in either code, we also compare how fast the rings fill and how much dust they hold. The ring masses agree to within $5\%$ (Figure~\ref{fig:surface_density}), and the efficiencies drop at nearly the same time (Figures~\ref{fig:difftest} and~\ref{fig:MoB_DiffTest_epsFlux}).

\begin{figure*}[t]
  \centering
  \includegraphics[width=0.85\linewidth]{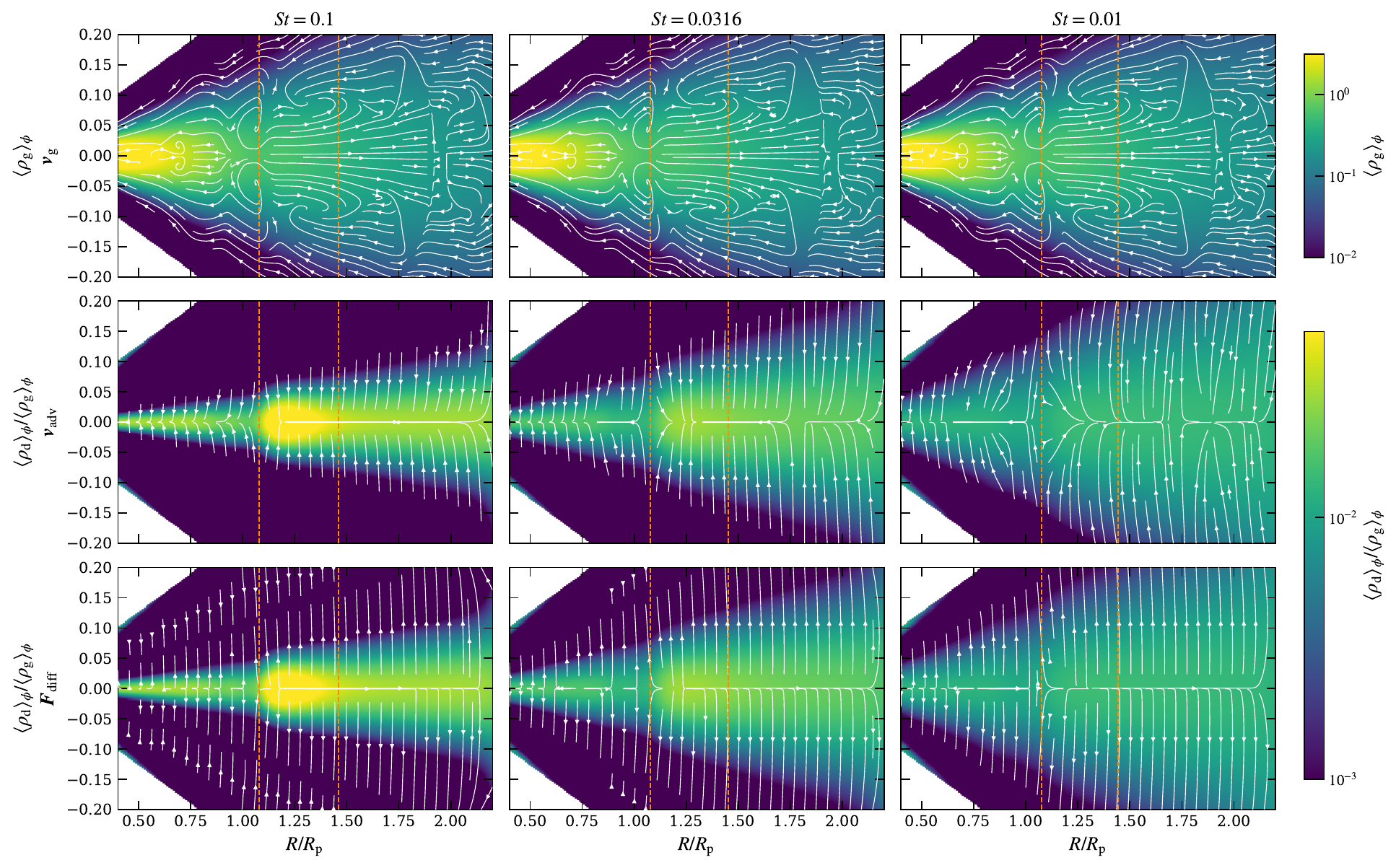}
  \caption{Azimuthally averaged FARGO3D meridional structure at $1500\,P$, showing that the gas circulates in the meridional plane near the planet while the dust stays in a settled midplane layer. Columns show ${\rm St}=0.1$, $0.0316$, and $0.01$. The top row shows gas density with gas-velocity streamlines. The middle and bottom rows show dust-to-gas ratio with advective dust-velocity and diffusive-flux streamlines, respectively. Orange dashed lines mark $R_{\rm in}$ and $R_{\rm out}$. Color scales are shared across columns. \label{fig:flux_rtheta}}

\medskip
  \centering
  \includegraphics[width=0.85\linewidth]{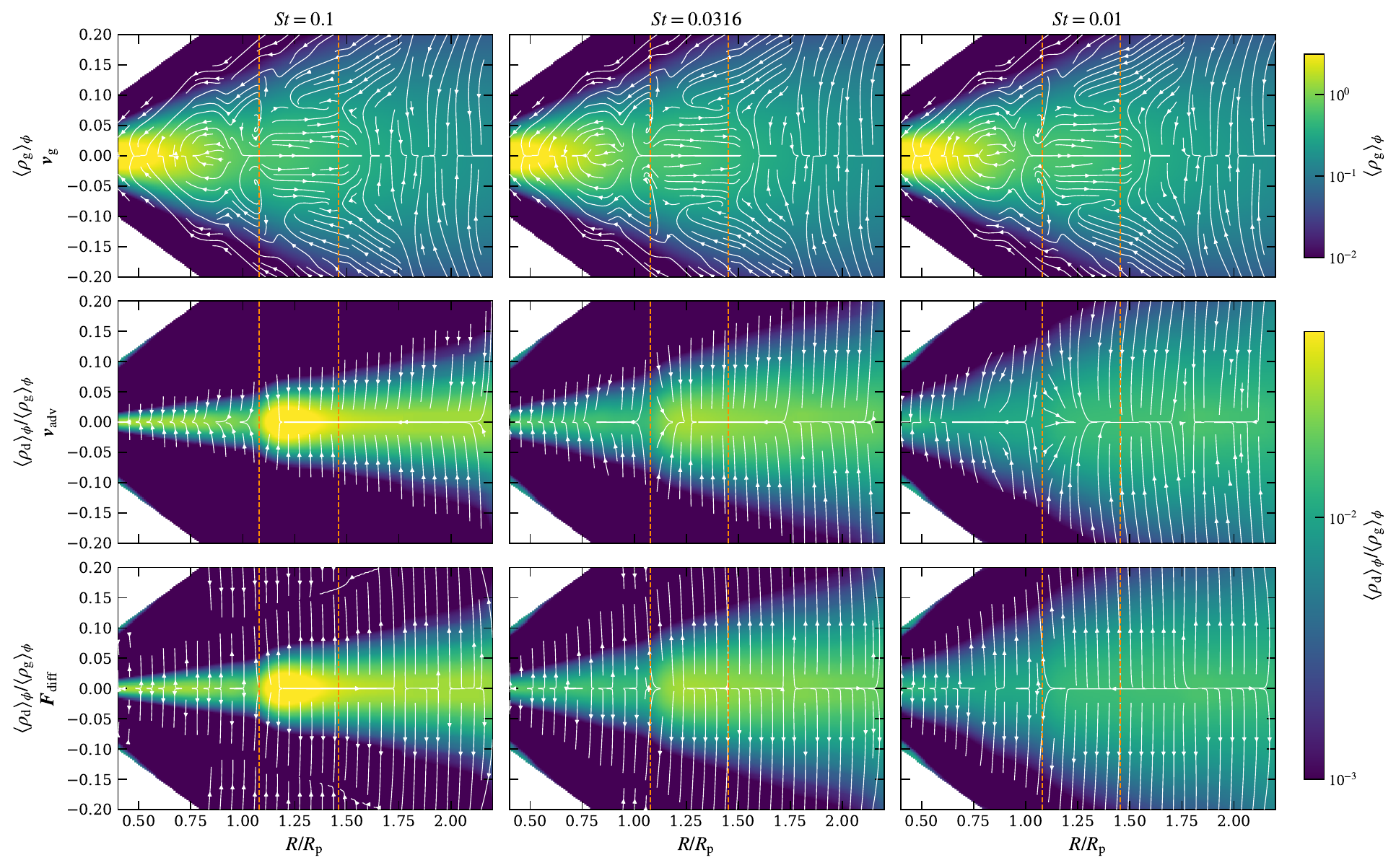}
  \caption{Same as Figure~\ref{fig:flux_rtheta}, for Athena++ \texttt{ContDiff}. The bottom-row streamlines use the reconstructed instantaneous diffusive mass flux. \label{fig:flux_rtheta_athena}}
\end{figure*}

In the diffusive runs, the pressure maximum stays in place throughout, and diffusion carries the dust out through the inner side of the ring. At first the concentration across the ring is almost uniform, and diffusion carries little dust. As drift piles dust up near the pressure maximum, the concentration gradient on the ring's inner side, where the dust concentration decreases toward the gap steepens, and the inward diffusion it drives (Equation~(\ref{eq:dust_diff_flux_tot})) grows along with the ring, negating a growing share of the incoming supply, so the ring grows more slowly and the trapping efficiency falls.

For ${\rm St}=0.01$, St=$\alpha$, and the pressure bump collects almost no extra dust---the dust mass between the late-time boundaries stays within a few percent of its value at release in either code. These grains drift toward the pressure maximum so slowly that diffusion carries them away about as fast as they arrive. Shortly after release, slightly more dust leaves through $R_{\rm in}$ than arrives through $R_{\rm out}$, so $\epsilon_M$ turns negative. We consider this loss a transient effect of the release of dust at 100$P$, in which dust that starts on the inner side of the ring diffuses into the gap before the supply from the outer disk arrives, and the deficit then decays toward zero.

In the azimuthally averaged meridional maps (Figures~\ref{fig:flux_rtheta} and~\ref{fig:flux_rtheta_athena}), the gas circulates in the same way in the two codes, entering the gap at an altitude and moving outward near the midplane, as in previous three-dimensional studies \citep{Fung2016ApJ,Bi2021ApJ,Bi2024ApJ}. The dust remains concentrated around the midplane, especially for St=0.1, and the diffusive-flux streamlines generally point away from the dust layer as expected. We find no dust-rich high-altitude flow channel in these azimuthal averages.

\begin{figure*}[t]
  \centering
  \includegraphics[width=0.8\linewidth]{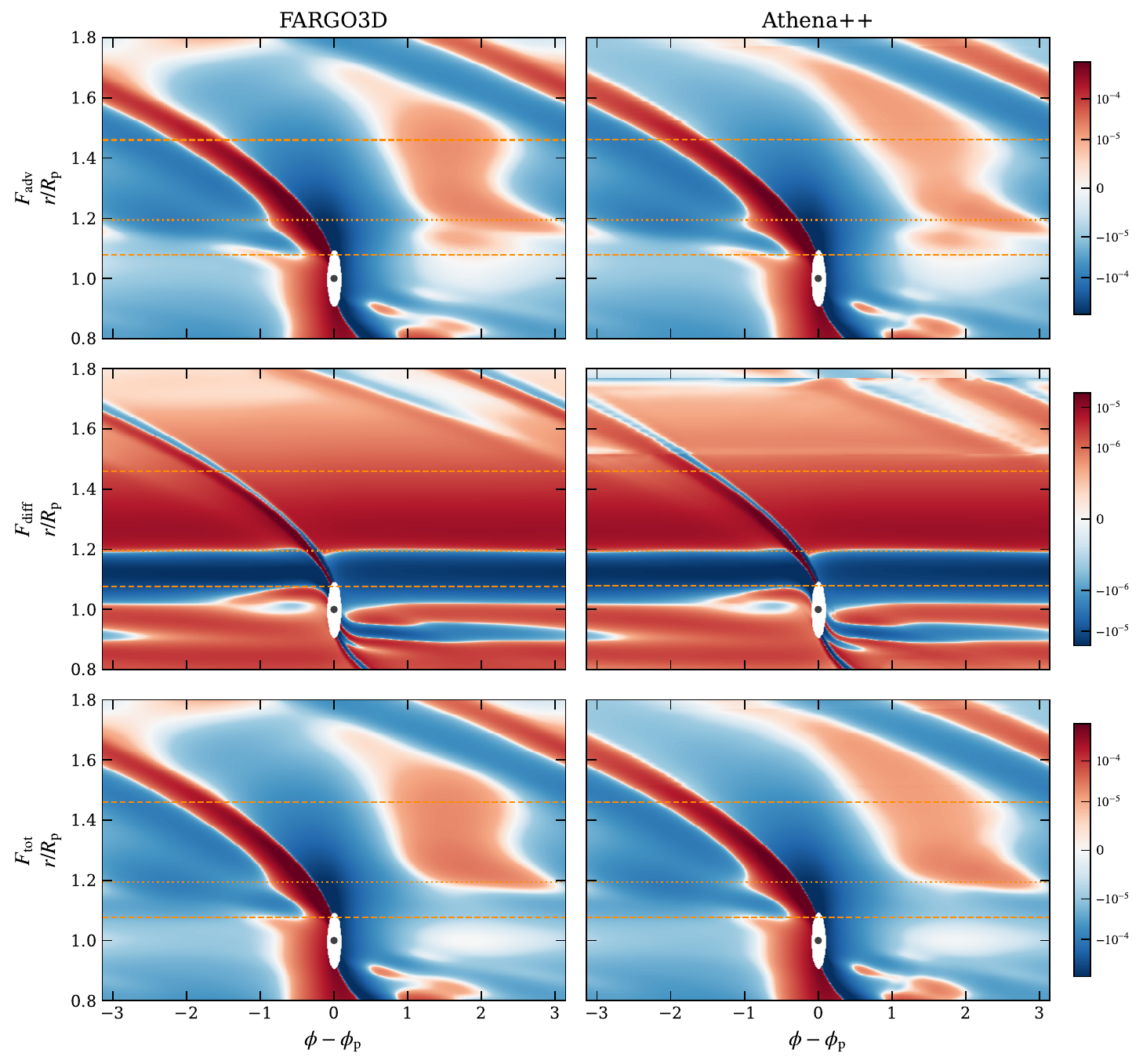}
  \caption{Midplane radial dust flux for ${\rm St}=0.1$ at $1500P$ for FARGO3D (left) and Athena++ (right), both with continuity-only diffusion. From top to bottom, the rows show $F_{\rm adv}$, $F_{\rm diff}$, and $F_{\rm tot}$. Orange dashed lines mark $R_{\rm in}$ and $R_{\rm out}$; the dotted line marks the peak of the azimuthally averaged dust surface density. A region of radius $2r_{\rm Hill}$ around the planet is masked. Red is outward and blue inward; each row shares a symmetric logarithmic color scale across codes. \label{fig:spiral_flux_rphi}}
\end{figure*}

The midplane radial-flux maps for ${\rm St}=0.1$ also agree closely between FARGO3D and Athena++ (Figure~\ref{fig:spiral_flux_rphi}). When we isolate advection from diffusion, we see that advection is driven by the planet-driven spiral flow and therefore exhibits azimuthal asymmetry. The diffusive flux is smaller in local amplitude but points inward along the ring's inner side at almost every azimuth. The same structure appears at other Stokes numbers in the FARGO3D maps (Appendix~\ref{app:full_flux_maps}).

Because these inward and outward advection alternate around the ring, most of the advective mass flux cancels. Diffusion on the other hand maintains near azimuthal symmetry following the dust concentration gradient, so its flux adds up around the ring, and it supplies more than half of the net inward mass flux. Athena++ gives nearly the same split between advective and diffusive flux. At $1500P$, using only the advective flux gives $\epsilon_{\rm flux}\sim0.55$--$0.75$ in FARGO3D; including diffusion reduces it to a few percent (Figure~\ref{fig:difftest}).

Closer to the planet, the dust-to-gas ratio reaches its minimum (Figure~\ref{fig:dustgas_rt}), so diffusion is directed toward the planet's orbit from both sides but more strongly so from the ring toward the planet.
We therefore interpret the maps as a two-stage path for dust grains, in which diffusion lets the dust out of the ring through its inner side and the planet-driven spiral carries it on through the gap and toward the inner disk.
Some of these leaked dust may be accreted by the planet which we do not explicitly resolve here but is a subject of our ongoing work (Li et al.~in prep).

\subsection{Numerical diffusion and the runs without explicit diffusion}\label{subsec:nodiff_results}

The \texttt{NoDiff} controls bound the numerical diffusion near the ring. Without explicit diffusion, the rings narrow to 5--6 grid cells at half maximum at ${\rm St}=0.1$, against about 25 cells with diffusion, and to 5--7 cells against 50--60 at ${\rm St}=0.01$. Since a ring's width grows roughly as $D_{\rm d}^{1/2}$ (the drift--diffusion relation of Section~\ref{subsec:trapstrength}), these widths suggest the numerical diffusivity at no more than $\sim0.1$ and $\sim0.01$ of the imposed one.
In the same \texttt{NoDiff} runs, the two codes differ by up to a factor of $\sim1.5$ in ring and inner-disk mass (and more in the nearly empty inner disks at the two larger Stokes numbers), likely because so little dust is left near the planet that small differences in gas transport or numerical diffusion can amplify the difference.

Without diffusion, the ${\rm St}=0.1$ and $0.0316$ runs reach perfect traps ($\epsilon_M=1$) in both codes (bottom rows of Figures~\ref{fig:difftest} and~\ref{fig:MoB_DiffTest_epsFlux}). Dust first piles up at the outer gap edge, where its inward drift slows and is opposed by the planet's spiral wakes. With no diffusion to counter settling, the ring then becomes dust-dominated. At ${\rm St}=0.1$, the midplane dust-to-gas ratio reaches $\sim20$, and the back-reaction of the dust on the gas flattens the midplane pressure gradient on the inner side of the ring to zero, which halts the leakage. Feedback weakens toward smaller St. The midplane dust-to-gas ratio reaches $\sim6$ at ${\rm St}=0.0316$, where the trap takes longer to seal, and only $\sim2$ at ${\rm St}=0.01$, where it keeps leaking.

At ${\rm St}=0.01$, $\epsilon_M$ keeps declining because of the outer boundary of the domain.  Both codes impose only the pressure-driven drift there, which at this ${\rm St}$ supplies too little dust, and without diffusion to refill the deficit the outer disk slowly empties, so the supply through $R_{\rm out}$ drops while the leak through $R_{\rm in}$ goes on. The outer disks of the two codes empty by about the same amount, so the slightly faster decline of $\epsilon_M$ in Athena++ is not solely because of the boundary conditions.

\subsection{Momentum carried by the diffusing dust}\label{subsec:closure_results}

To test the effect of explicit inclusion of dust diffusion in the momentum equation, we compare the \texttt{Canonical} and \texttt{ContDiff} runs of Athena++.
The two runs give almost exactly the same dust and gas profiles (see Figure \ref{fig:surface_density}).
Their gas columns agree to better than $2\times10^{-4}$. The individual flux components at $R_{\rm in}$ are also similar (Figure~\ref{fig:MoB_DiffTest_epsFlux}), and the trapping efficiencies agree to within $0.001$.
The ring masses also agree to within $1\%$ at all three Stokes numbers.

We also compare the mass-weighted root-mean-squared dust height $H_{\rm d}$ at $1500P$ with the settling--diffusion equilibrium \citep[e.g.,][]{Youdin2007Icarus},
\begin{equation}
\frac{H_{\rm d}}{H_{\rm g}}=\left(\frac{\alpha_D}{\alpha_D+{\rm St}}\right)^{1/2}.
\label{eq:settling_equilibrium}
\end{equation}
The heights of the dust disk measured in our simulations are within $2\%$ of the above equilibrium prediction for all three Stokes numbers, and the two diffusion schemes (\texttt{Canonical} and \texttt{ContDiff}) find heights consistent to $1\%$.

The canonical and continuity-only diffusion closures provide results that are so similar because the diffusing dust in our continuity-only runs already moves with the local orbital velocity, which Galilean invariance requires. FARGO3D keeps the dust velocity fixed during the diffusion step (Section~\ref{subsec:equations}), and the orbital advection of Athena++ uses the diffusive mass flux. The two closures differ only in whether the diffusing dust keeps the angular momentum of its starting radius. Dust that diffuses inward across the inner side of a ring arrives with the larger angular momentum of the radius it came from, then rotates slightly faster than its surroundings and drifts a little outward, back toward the ring \citep{Tominaga2019ApJ,Binkert2023MNRASb}.

To estimate the effect of this extra torque, we take an axisymmetric, nearly circular flow with the specific angular momentum $\ell=Rv_\phi$ and limit the direction of diffusion to radial only, further ignoring time dependence. Relative to diffusion at fixed velocity (Equation~(\ref{eq:dust_mom_cont})), the leading extra torque is then
\begin{equation}
\Delta\mathcal{T}_{\rm dif}\simeq-\mathscr{F}_{{\rm dif},R}\frac{\partial\ell}{\partial R}.
\label{eq:torque}
\end{equation}
For a smooth Keplerian ring that evolves slowly and has little feedback, balancing this torque with drag and the epicyclic response gives the extra drift. Defining $\delta v_i \equiv v_{d,i}^{\rm can}-v_{d,i}^{\rm CD}$ as the velocity difference between the \texttt{Canonical} (can) and \texttt{ContDiff} (CD) closures with $i \in [R,\phi]$, the differences in the radial and azimuthal momentum balances satisfy $\delta v_R \simeq 2{\rm St}\,\delta v_\phi$ and $\delta v_\phi \simeq -{\rm St} (\delta v_R+v_{d,\rm dif,R})/2$. For inward diffusion across the inner side of the ring,
$v_{d,\rm dif,R}<0$, and we can evaluate the velocity differences:
\begin{equation}
\begin{aligned}
\delta v_\phi&\simeq\frac{{\rm St}}{2(1+{\rm St}^2)}\,|v_{d,\rm dif,R}|,\\
\delta v_R&\simeq2{\rm St}\,\delta v_\phi=\frac{{\rm St}^2}{1+{\rm St}^2}\,|v_{d,\rm dif,R}|.
\end{aligned}
\label{eq:am_estimate}
\end{equation}
These velocity differences are only on the order of a few percent of $|v_{\rm dif}|$ at ${\rm St}=0.1$ and less for smaller grains, in agreement with the measured difference in the dust collected in the rings between the two runs.

The differences are small because the extra angular momentum is transferred to the gas within just one stopping time.
Furthermore, near $R_{\rm in}$, the gas is thirty to a hundred times heavier than the dust ($\rho_{\rm d}/\rho_{\rm g}\approx0.01$--$0.03$) so the gas barely moves in spite of the extra angular momentum. With $|v_{\rm dif}|\approx0.002$--$0.01c_{\rm s}$ there, the torque should change the gas density by just $(\rho_{\rm d}/\rho_{\rm g})|v_{\rm dif}|/c_{\rm s}\sim10^{-4}$, which agrees with the measured differences between the two runs.

\section{Discussion and Conclusions}\label{sec:discussion}
\subsection{Leakage in 2D vs.~3D}\label{subsec:2d3d}

H25 found more leakage in their 3D simulations than in their 2D ones. A 2D model projects physical quantities over height, essentially losing the vertical information, so the 2D vs.~3D difference was interpreted as due to asymmetry in vertical direction in the dust flow.
To test whether this difference between 2D and 3D runs also holds across different codes, we ran two-dimensional $(R,\phi)$ versions of the \texttt{ContDiff} simulations with both FARGO3D and Athena++, using the same parameters, radial domain, and the finest radial resolution consistent with that of 3D runs.
We release the dust again at $100P$ and take the radial boundaries of the trap using the same pressure gradient criteria using the gas surface density.

\begin{figure*}[htbp]
  \centering
  \includegraphics[width=\linewidth]{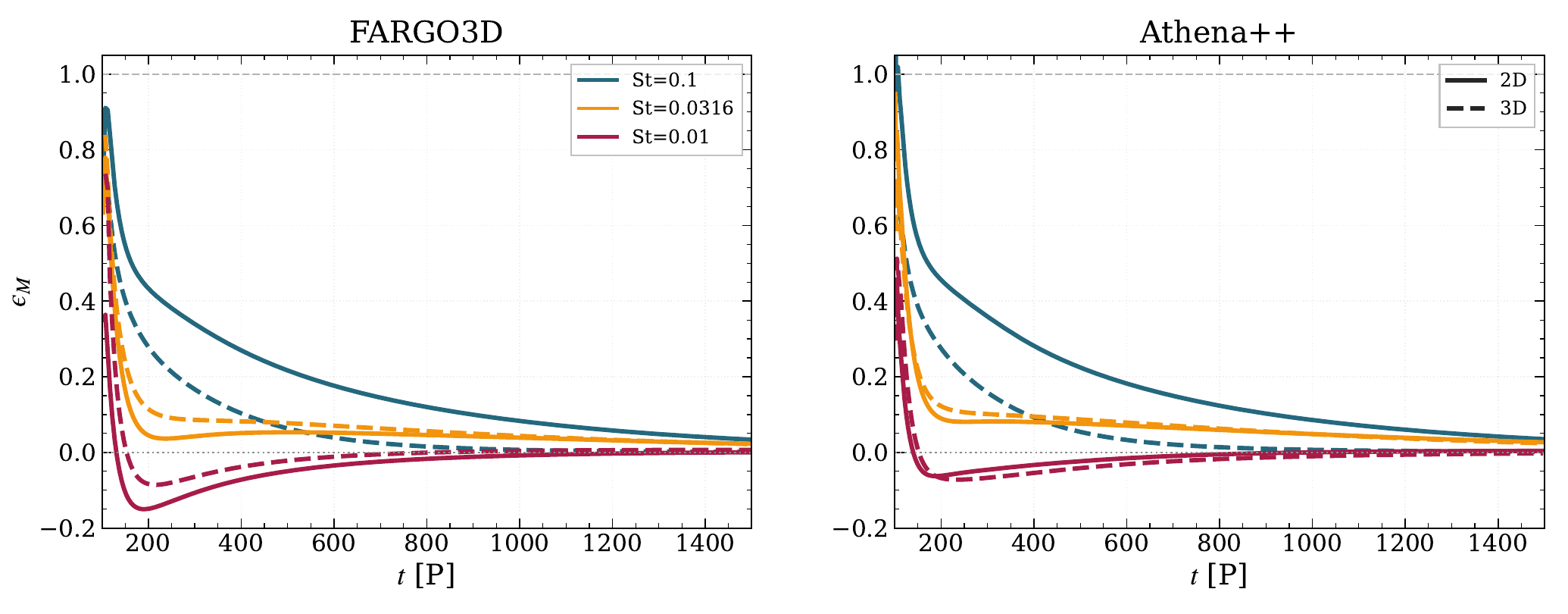}
  \caption{Trapping efficiency $\epsilon_M$ of the \texttt{ContDiff} runs in two (solid) and three (dashed) dimensions, for FARGO3D (left) and Athena++ (right). Different colors denote ${\rm St}$. The Athena++ runs with the momentum-carrying closure give the same curves. We observe higher $\epsilon_M$ in 2D compared to 3D for St=0.1, in qualitative agreement with H25, although they asymptote to the same steady-state value of $\epsilon_M \rightarrow 0$ by 1500$P$. By contrast, we see little difference between 2D and 3D for smaller St. The general behavior agrees well between FARGO3D and Athena++. \label{fig:eps_2d3d}}
\end{figure*}

As Figure \ref{fig:eps_2d3d} demonstrates, the difference in 2D and 3D is most pronounced for St = 0.1 with only marginal difference for smaller grains---a universal result across FARGO3D and Athena++.
Like H25, St=0.1 grains are much more trapped in 2D runs although given enough time, the trapping efficiency of 2D and 3D runs converge.

\begin{figure*}[htbp]
  \centering
  \includegraphics[width=\linewidth]{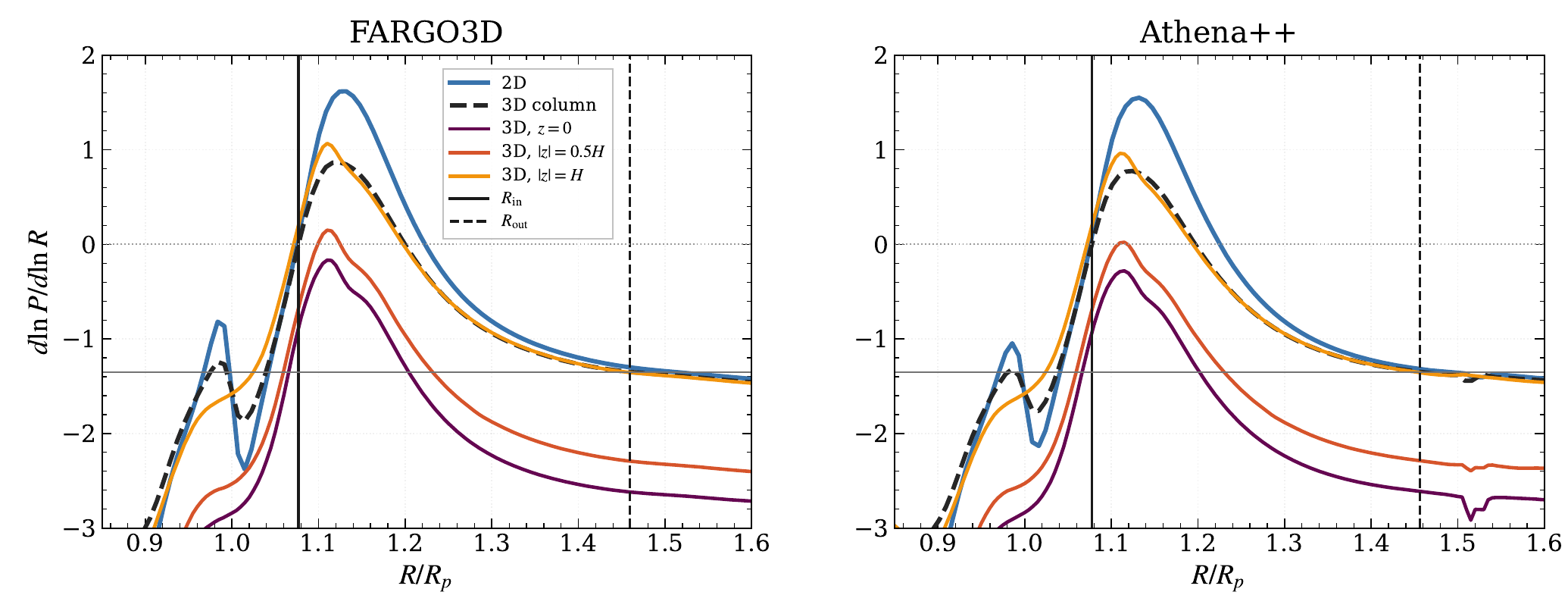}
  \caption{Azimuthally averaged radial pressure gradient at $1500P$ for ${\rm St}=0.1$, for FARGO3D (left) and Athena++ (right). The blue and black dashed curves use the column pressure $\Pi_\Sigma$ of the two- and three-dimensional runs; the other curves use $\rho_{\rm g}c_{\rm s,init}^2$ of the three-dimensional runs at the midplane and at $|z|=0.5H_{\rm g}$ and $H_{\rm g}$. Vertical lines mark $R_{\rm in}$ and $R_{\rm out}$ of the three-dimensional runs, and the gray line $\mca{G}=-1.35$. The small dip at $R=1.52R_{\rm p}$ in Athena++ comes from the boundary of the finest mesh level. We find that the pressure gradient stays negative at all radii in the midplane and only attains locally non-negative values at higher altitudes. The column pressure gradient in 2D simulations show noticeably steeper slope compared to that in 3D. \label{fig:G_2d3d}}
\end{figure*}

What may be the physical reason behind the dimensional difference that is particularly pronounced for higher St? Unlike lower St, St=0.1 grains are tightly concentrated in the midplane (below $\sim$0.35$H_{\rm g}$; c.f.~Equation~(\ref{eq:settling_equilibrium})) so their motion is influenced by the {\it midplane} pressure gradient. As illustrated in Figure~\ref{fig:G_2d3d}, the azimuthally averaged pressure gradient always stays negative at all radii at the midplane (``3D, $z=0$'') which formally would locally slow down the inward drift of St=0.1 grains but not stop it. By contrast, the pressure gradient in 2D runs (effectively a column-integrated gradient) does reach positive values---and more strongly so compared to column-integrated 3D pressure gradient---within the trap which would formally halt the inward drift of grains, explaining the higher trapping efficiency in 2D vs.~3D.

Such geometric difference in leakage is muted for smaller grains because they are more vertically distributed so their motion is affected by the overall vertical profile of the pressure gradient, which does reach locally positive values within the pressure bump at higher altitudes. Nevertheless, these grains still leak profusely in both 2D and 3D as St $\rightarrow \alpha$, diffusion starts to dominate over aerodynamic drag.

\subsection{Conclusions}\label{subsec:summary}
We used FARGO3D and Athena++ to simulate a $2.4M_{\rm th}$ planet in a disk with $\alpha=10^{-2}$ and dust with ${\rm St}=0.01$--$0.1$, to see whether the leak of its dust trap holds up across different numerical schemes and methods, focusing particularly on the different treatment of dust diffusion. This is the first comparison between codes that follows the dust mass flux through a planet-induced pressure bump and splits it into its advective and diffusive parts. Our main findings are:
\begin{enumerate}
\item By $1500P$ each ring passes on more than $97\%$ of the dust that reaches it ($\epsilon_M<0.03$), yet the ring is still there, suggesting the dust trap has reached a near steady state. The two codes agree on the ring mass and on the level of leakage, although the pressure gradient outside the gap peaks $12$--$20\%$ higher in FARGO3D.
\item The dust escapes the trap mainly by diffusing inward through the ring's inner side.
The advective flux is non-axisymmetric, largely determined by planet-driven spirals and therefore cancel out in the vicinity of the ring.
Instead, the spiral can carry the leaked dust toward the planet, transporting some toward the inner disk.
\item Numerical diffusion is at least ten times weaker than the imposed one. Without explicit diffusion (\texttt{NoDiff}) the rings shrink to a quarter of their width or less, and the ring width roughly scales as $D_{\rm d}^{1/2}$. The traps feature 100\% efficiency at ${\rm St}=0.1$ without explicit diffusion, because the feedback of the dust-dominated ring flattens the midplane pressure gradient.  At ${\rm St}=0.01$ the feedback is weaker and the traps still let $20$--$50\%$ of the supply through, with Athena++ showing more leakage than FARGO3D and the outer boundary condition lowering these efficiencies further over time (Section~\ref{subsec:nodiff_results}).
\item In Athena++, letting the diffusing dust carry momentum changes the ring peaks, the dust layer thickness, and the degree of leakage only by a percent or less. Drag removes the extra angular momentum of these tightly coupled grains within about a stopping time, and there is too little dust to meaningfully move the gas. This canonical closure (as opposed to accounting for diffusion in the continuity equation only) is the physically better choice, but its effect is muted for St $\ll$ 1 and with low dust-to-gas ratio.
\item The ${\rm St}=0.1$ dust stay more efficiently trapped in a ring in 2D, as in H25. In 3D, the azimuthally averaged pressure maximum of the bump exists only above the midplane, higher than where the most settled grains reach so the grains can slow down but never formally halt. The column-integrated pressure bump is also steeper in 2D which leads to an overestimation of the trapping efficiency.
\end{enumerate}

We have limited our analysis to $\alpha = 0.01$. Since the leakage of dust out of the trap is largely governed by diffusion, we expect stronger trapping in disks with low $\alpha$. In fact, the sharpness of the dust rings and resolved gas line measurements suggest $\alpha\lesssim10^{-3}$ in many outer disks \citep[e.g.,][]{Pinte2016ApJ,Flaherty2020ApJ,Villenave2020AA,Villenave2022ApJ,Rosotti2023NewAR}. \citet{Lee2024ApJL} and \citet{Wu26} report similarly low $\alpha$ from their analysis of ringed protoplanetary disks where they reconcile the measured width and mass of the dust ring with the initial Class 0/I disk mass budget using dust equation of motion.\footnote{In wind-driven disks, however, gas flows that change direction with height spread strongly coupled dust radially as fast as turbulence with $\alpha\sim10^{-2}$ would, even when the turbulence itself has $\alpha<10^{-4}$ \citep{Hu2021MNRAS}, and small grains can follow the accretion across a planet's gap in channels between the spiral arms \citep{Hsu2026MNRAS}.}
In a companion paper (R.~Li \& E.~J.~Lee, in preparation), we will present a full parameter study showing
that the leakage depends not on $\alpha$ alone but on ${\rm St}/\alpha$ and the strength of the pressure bump.

\begin{acknowledgments}
We thank Zhaohuan Zhu for helpful discussions. R.L. acknowledges support from the Heising-Simons Foundation 51 Pegasi b Fellowship. E.J.L. was supported by NSF Research grant 2509275. F.Y. used Claude (Anthropic) to help with the writing and with code review, and all output was checked by the authors. This research was enabled in part by support provided by the BC DRI Group, Calcul Qu\'ebec (\url{https://www.calculquebec.ca/}), Compute Ontario (\url{https://www.computeontario.ca/}), and the Digital Research Alliance of Canada (\url{https://alliancecan.ca/}). The simulations were run on the Fir cluster at Simon Fraser University, the Nibi cluster operated by SHARCNET at the University of Waterloo, the Rorqual cluster at the \'Ecole de technologie sup\'erieure, and the Trillium supercomputer at the SciNet HPC Consortium \citep{Loken2010JPhCS,Ponce2019arXiv}. SciNet is funded by Innovation, Science and Economic Development Canada; the Digital Research Alliance of Canada; the Ontario Research Fund: Research Excellence; and the University of Toronto.
\end{acknowledgments}

\begin{contribution}
FY performed FARGO3D simulations, carried out detailed code comparison and debugging, and drafted the paper. RL performed Athena++ simulations, carried out detailed code comparison and debugging, and reviewed and contributed to writing. EJL provided overall supervision, reviewed and contributed to writing.
\end{contribution}

\software{FARGO3D~\citep{Benitez-Llambay2016ApJS}, Athena++~\citep{Stone2020ApJS}, NumPy~\citep{Harris2020Nature}, SciPy~\citep{Virtanen2020NatMe}, Matplotlib~\citep{Hunter2007CSE}, h5py~\citep{Collette2013pyhd}}

\appendix
\counterwithin{figure}{section}
\counterwithin{equation}{section}

\section{Sensitivity to the outer trap boundary}\label{app:outer_boundary}

\begin{figure*}[t]
\centering
\includegraphics[width=\linewidth]{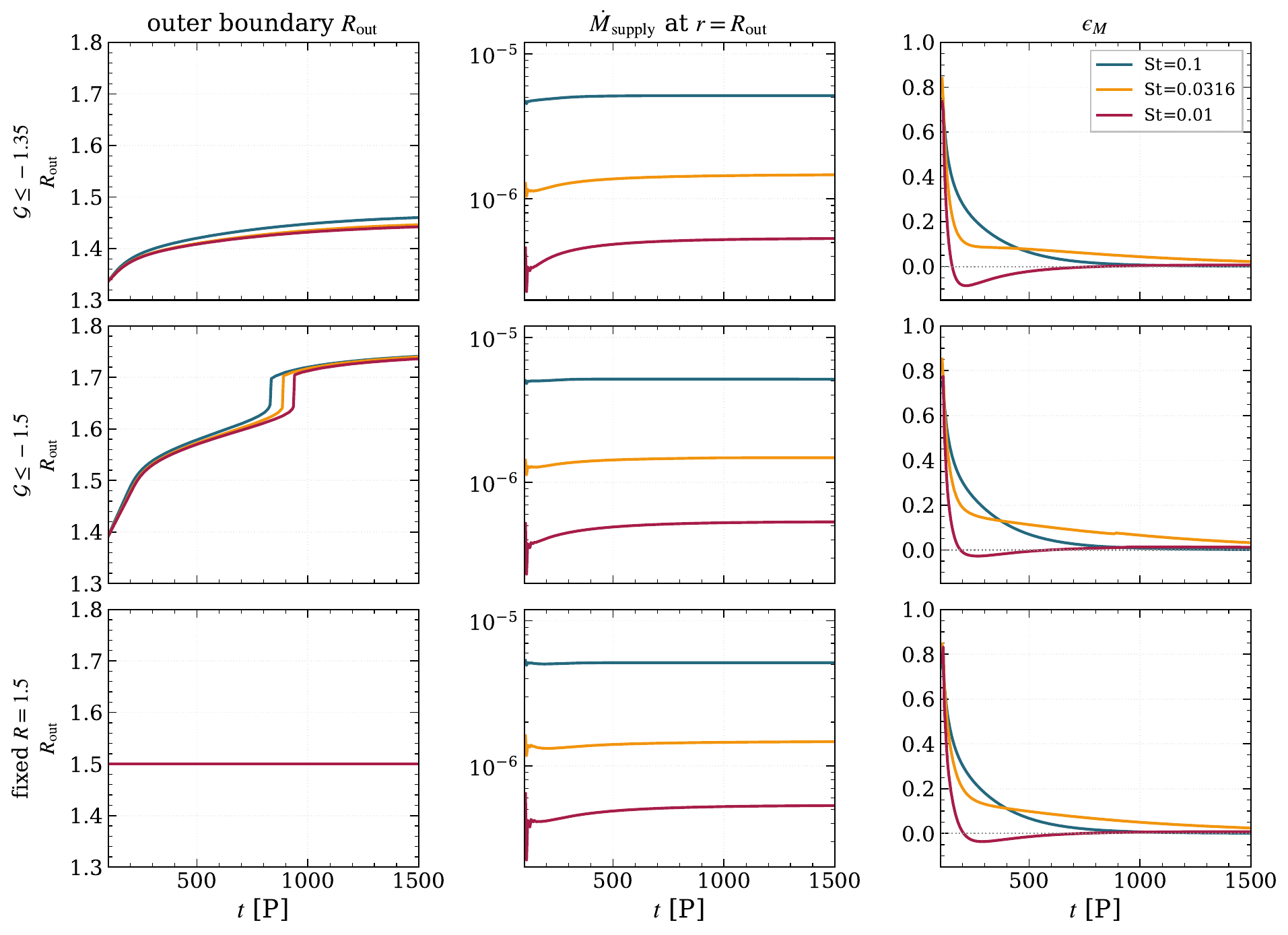}
\caption{Sensitivity to $R_{\rm out}$. Rows use $\mca{G}\leq-1.35$, $\mca{G}\leq-1.5$, and $R_{\rm out}=1.5R_{\rm p}$. Columns show $R_{\rm out}$, the inward supply flux at that radius, and $\epsilon_M$; color denotes ${\rm St}$. \label{fig:outer_boundary}}
\end{figure*}

We recalculate the FARGO3D mass budget for $\mca{G}\leq-1.5$ and for fixed $R_{\rm out}=1.5R_{\rm p}$. We test only FARGO3D, since in Athena++ the crossing $\mca{G}=-1.5$ lies outside the finest mesh level. The efficiency at $1500P$ stays below $0.035$ for all three choices, with differences of about $1\%$ in the inferred supply (Figure~\ref{fig:outer_boundary}). The choice of $R_{\rm out}$ mainly changes the depth of the early negative dip at ${\rm St}=0.01$.

\section{Full-disk FARGO3D midplane flux maps}\label{app:full_flux_maps}

\begin{figure*}[t]
\centering
\includegraphics[width=\linewidth]{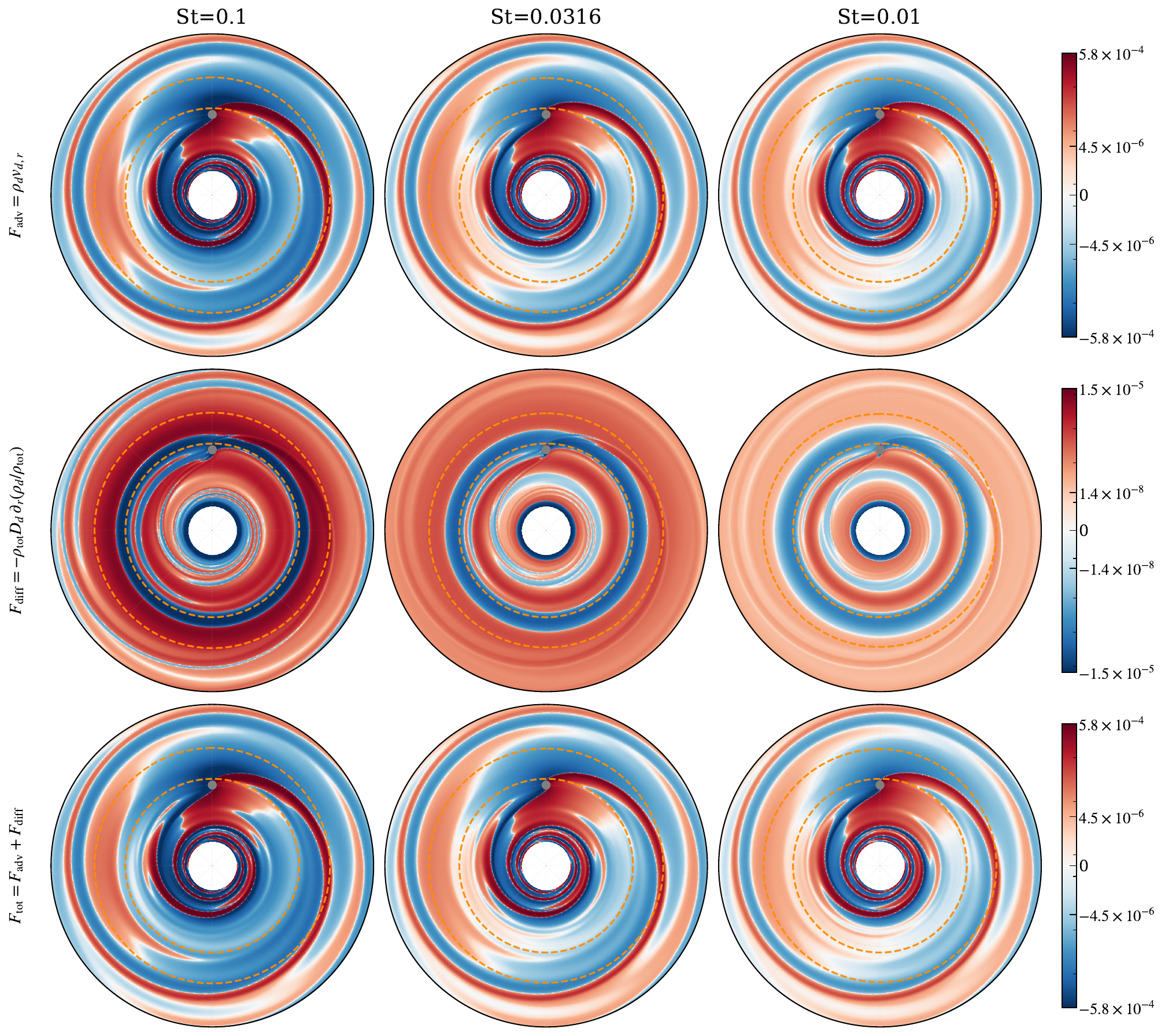}
\caption{FARGO3D midplane radial dust flux at $1500\,P$. Rows show $F_{\rm adv}$, $F_{\rm diff}$, and $F_{\rm tot}$; columns show ${\rm St}=0.1$, $0.0316$, and $0.01$. Red is outward and blue inward. Orange dashed circles mark $R_{\rm in}$ and $R_{\rm out}$, and the gray dot marks the planet. Each row shares a symmetric logarithmic scale across columns. \label{fig:flux_rphi}}
\end{figure*}

Figure~\ref{fig:flux_rphi} extends the FARGO3D midplane flux decomposition to the full disk and all three Stokes numbers. Spiral structure is present in $F_{\rm adv}$, and an inward diffusive band follows the inner side of the ring at every ${\rm St}$. The diffusive band is weaker at ${\rm St}=0.01$ than at $0.1$ on the shared color scale, consistent with the smaller $|\nabla C|$ of the broader, lower-contrast ring (Figure~\ref{fig:surface_density}).

\section{The dust module: modifications and tests}\label{app:momdiff}

\begin{figure*}[tp]
\centering
\includegraphics[width=\linewidth]{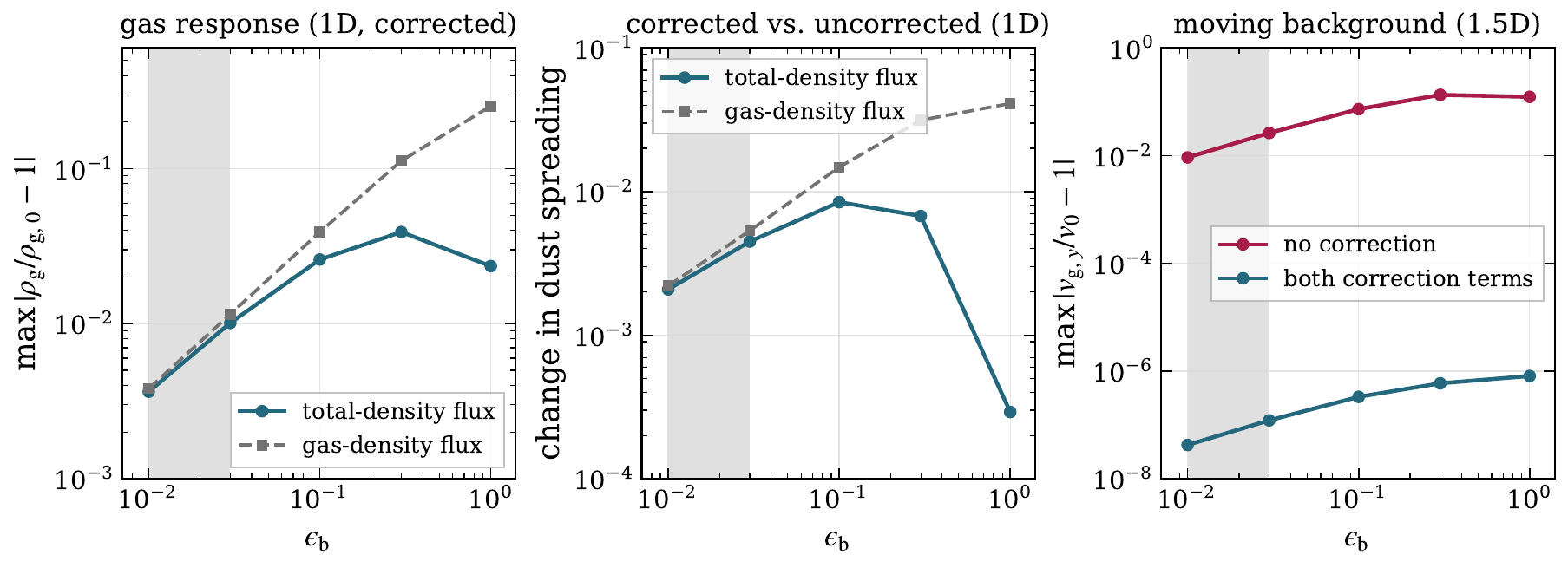}
\caption{One-dimensional dust-diffusion tests of \citet{Huang2022ApJS} at $t=5$ against the background dust-to-gas ratio $\epsilon_{\rm b}$. Left: largest change of the gas density with both correction terms, for the total-density flux of Equation~(\ref{eq:dust_diff_flux_tot}) (solid) and the gas-density form (dashed). Middle: relative change in the growth of the dust variance between the corrected and uncorrected runs, with line styles as on the left. Right: largest deviation of the gas velocity from the background flow $v_0$ in the 1.5D test, without correction and with both terms. The shaded band marks the dust-to-gas ratios near $R_{\rm in}$ in our planet simulations.\label{fig:momcorr_eps}}
\end{figure*}

\begin{figure*}[p]
\centering
\includegraphics[width=0.62\linewidth]{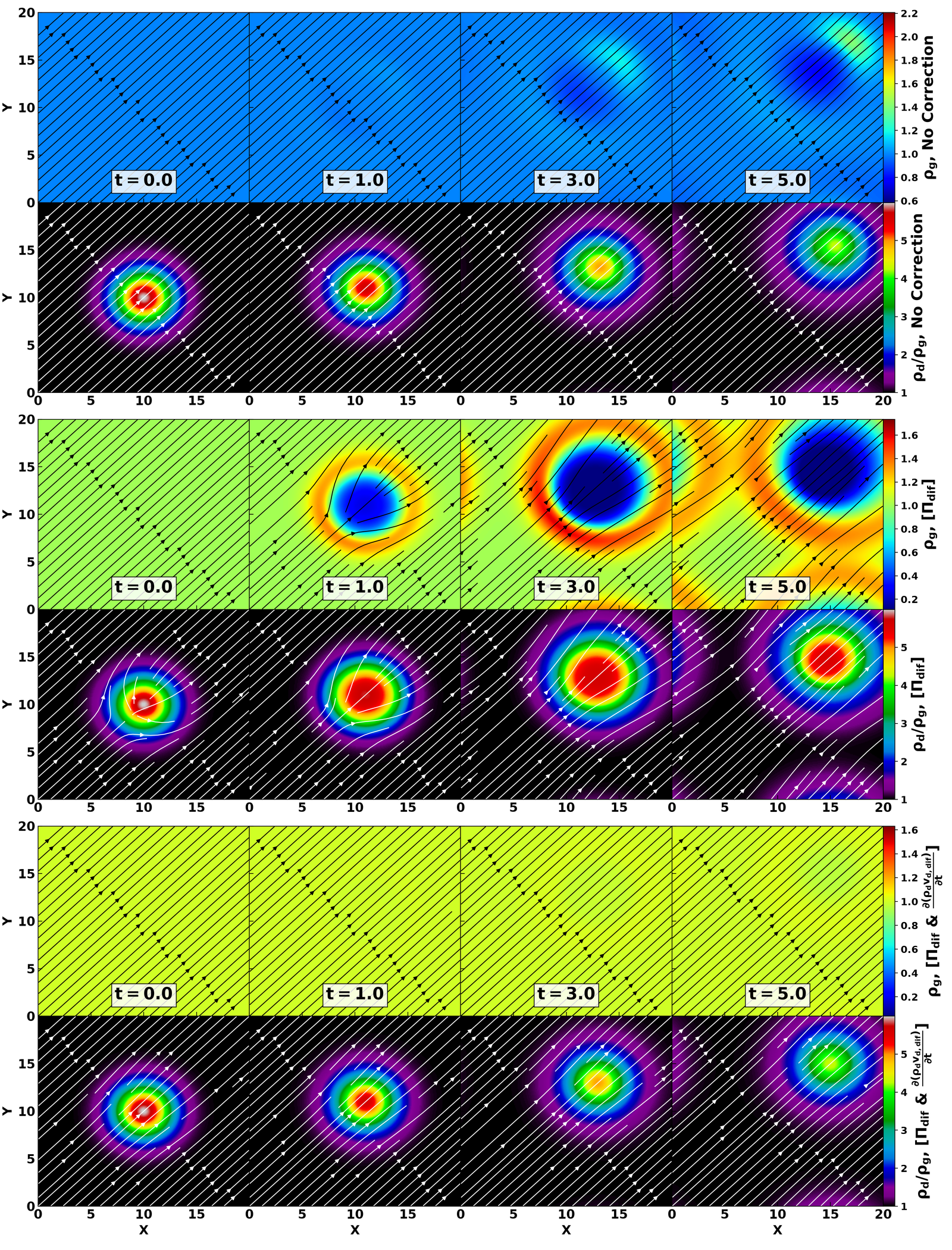}
\caption{Two-dimensional dust-diffusion test with a background flow along the diagonal, run with the modified module and shown in the layout and colour scales of Figure~4 of \citet{Huang2022ApJS}. Pairs of rows show the gas density and the dust-to-gas ratio without correction, with $\mbs{\Pi}_{\rm dif}$ only, and with both correction terms; columns show $t=0$, $1$, $3$, and $5$. Black (white) lines are gas (dust) streamlines.\label{fig:momcorr_2d}}
\end{figure*}

\subsection{Modifications}\label{app:momdiff_changes}

We implemented five modifications to the dust module of \citet{Huang2022ApJS}. At each integration stage, the explicit flux, diffusion, and source-term updates precede the implicit drag solve. The solver uses their net momentum change as a known rate (Equations~29 and~30 of \citealt{Huang2022ApJS}),
\begin{equation}
\mbs{G}_M=\frac{\mbs{M}^{(2)}-\mbs{M}^{(1)}}{\Delta t},
\label{eq:GM}
\end{equation}
where $\mbs{M}^{(1)}$ and $\mbs{M}^{(2)}$ are the momenta before and after the explicit updates. For dust, the momentum entering the drag solver is $\mbs{M}=\rho_{\rm d}\mbs{v}_{\rm d}$ (Equations~15 and~16 of \citealt{Huang2022ApJS}). The rate $\mbs{G}_M$ must contain all explicit momentum changes (their Section~2.3.3), because any change left out is coupled to drag only at first order and breaks the equilibrium between drag and the other forces.

The first modification applies to all Athena++ runs. Planetary and indirect gravity enter the dust equations as user-defined source terms, which without a specified task ordering can be left out of from $\mbs{G}_M$ or overwritten during stage updates. We apply it after the stage update but before recording $\mbs{M}^{(2)}$, so that planetary gravity and drag are coupled in the same implicit solve.

The remaining four modifications concern the canonical closure, whose conserved dust momentum is $\mbs{U}_{\rm d}=\rho_{\rm d}(\mbs{v}_{\rm d}+\mbs{v}_{\rm d,dif})$ (Equation~31 of \citealt{Huang2022ApJS}). Its diffusive contribution is removed when conserved variables are converted to primitive variables at the end of each stage (step~8 in their flow chart). Because the drag acts on $\mbs{v}_{\rm d}$ alone, we use
\begin{equation}
\mbs{M}_{\rm d}^{(2)}=\mbs{U}_{\rm d}^{(2)}-\rho_{\rm d}\mbs{v}_{\rm d,dif}^{(2)},
\label{eq:GM_dust}
\end{equation}
in Equation~(\ref{eq:GM}). If $\mbs{U}_{\rm d}$ were used there directly, drag would relax the total velocity, including the diffusive component, toward $\mbs{v}_{\rm g}$. In our VL2--implicit implementation it would damp roughly half the diffusive flux when $\Delta t\ll t_{\rm s}$, with greater damping at larger $\Delta t/t_{\rm s}$, and would underestimate the settled dust scale height.

We also evaluate frictional heating from the velocity component on which drag acts (Equation~22 of \citealt{Huang2022ApJS}). Before and after each drag step, this velocity is
\begin{equation}
\mbs{v}_{\rm d}=\frac{\mbs{U}_{\rm d}-\rho_{\rm d}\mbs{v}_{\rm d,dif}}{\rho_{\rm d}}.
\label{eq:vd_from_U}
\end{equation}
With $\mbs{U}_{\rm d}/\rho_{\rm d}$ in its place, the heating picks up a term proportional to $\Delta\mbs{M}_{\rm d}\cdot\mbs{v}_{\rm d,dif}$, which has no fixed sign and can turn it negative.

The orbital-advection remap must also transport the stored $\rho_{\rm d}\mbs{v}_{\rm d,dif}$ together with the conserved variables, or Equation~(\ref{eq:vd_from_U}) mixes momentum advected into a cell with diffusive momentum left from the previous stage, an error that is largest where little dust is left.

Separately, we corrected the donor-cell selection in the advection of the stored dust diffusive momentum $\rho_{\rm d}\mbs{v}_{\rm d,dif}$. The upwind cell is now selected by the sign of the face velocity, rather than the sign of the product of the two neighboring cell velocities, which can incorrectly select the downwind cell when both velocities are negative. This correction has a negligible effect on our results.

With these modifications, one- and two-dimensional settling tests recover the equilibrium of Equation~(\ref{eq:settling_equilibrium}) to within $1\%$ for every drag integrator. The two diffusion closures (\texttt{ContDiff} vs.~ \texttt{Canonical}) also agree much more closely after these fixes in the global planet simulations (Section~\ref{subsec:closure_results}).

\subsection{Tests of the momentum correction}\label{app:momdiff_tests}

We repeated the dust-diffusion tests of \citet[][Section~3.2]{Huang2022ApJS} with the modified module with aforementioned fixes (Section \ref{app:momdiff_changes}). A Gaussian dust distribution, $\rho_{\rm d}=\epsilon_{\rm b}\{1+5\exp[-(x-10)^2/8]\}$, sits in uniform gas with $\rho_{\rm g}=c_{\rm s}=1$, $t_{\rm s}=0.01$, and $\nu=D_{\rm d}=1$, in a periodic domain of length 20 with 256 cells per dimension; their tests use $\epsilon_{\rm b}=1$. In the 1.5D test both fluids also move with $v_y=v_0=1$, and in the 2D test the distribution is a two-dimensional Gaussian and the flow runs along the diagonal. The canonical closure needs the stored momentum $\rho_{\rm d}\mbs{v}_{\rm d,dif}$ at $t=0$. We set it to the diffusive flux the code computes from the initial state, so that the first step leaves the dust velocity unchanged. With the module before our changes, we recover their Figures~3 and~4. As in \citet{Huang2022ApJS}, the two correction terms are the diffusive momentum $\rho_{\rm d}\mbs{v}_{\rm d,dif}$ in the time derivative and the diffusive momentum flux $\mbs{\Pi}_{\rm dif}$ of Equation~(\ref{eq:dust_mom_athena}).

Figure~\ref{fig:momcorr_eps} shows the one-dimensional tests at $t=5$ for $\epsilon_{\rm b}$ between $0.01$ and $1$. In the moving test the corrections are needed for Galilean invariance, but they barely change how fast the dust spreads. Without the corrections, the moving gas of the 1.5D test develops velocity variations of up to $14\%$ of $v_0$, roughly in proportion to $\epsilon_{\rm b}$; with both terms they stay below $10^{-6}$, as \citet{Huang2022ApJS} found. The dust spreads at the same rate with and without the corrections to within $1\%$. With both terms the gas density changes by at most $4\%$, and by $1\%$ or less for $\epsilon_{\rm b}\le0.03$, which covers the dust-to-gas ratios near $R_{\rm in}$ in our rings. Using the total-density flux in Equation~(\ref{eq:dust_diff_flux_tot}) keeps this gas response small at high dust-to-gas ratio; if instead we chose just the gas-density in the flux equation, the changes would go up to $25\%$ at $\epsilon_{\rm b}=1$. The two choices agree with each other for $\epsilon_{\rm b}\lesssim0.03$. The two-dimensional test (Figure~\ref{fig:momcorr_2d}) shows the same. Without the corrections, and with $\mbs{\Pi}_{\rm dif}$ alone, the gas develops structure that moves with the flow; with both terms it stays within $5\%$ of uniform, and the dust spreads into a circular pattern.

\section{Conservation of angular momentum}\label{app:cam}

Athena++ evolves the azimuthal component of the linear momentum rather than the angular momentum, and discretizes the geometric source terms in curvilinear coordinates so that the discrete angular momentum is conserved to machine precision \citep{Stone2020ApJS}. \citet{Aoyama2023ApJ} extended this property to a rotating frame in spherical-polar coordinates. It is lost, however, with orbital advection and across refinement levels.

In this work, to maintain angular momentum conservation with orbital advection and mesh refinement, we implemented three modifications for the gas and dust: the azimuthal source terms of orbital advection use face-averaged rather than cell-center radii, restriction and prolongation between refinement levels operate on angular momentum rather than azimuthal momentum density (with a matching adjustment to the gas kinetic energy), and flux corrections at fine/coarse interfaces transfer angular momentum rather than azimuthal momentum. Here, angular momentum refers to the inertial-frame quantity, including the contributions from the stored azimuthal momentum and the background flow due to orbital advection and, if applicable, frame rotation. Our simulations use orbital advection in a non-rotating frame. In a closed spherical-polar box without viscosity, the total angular momentum of gas and dust is then conserved to round-off on uniform, statically refined, and adaptively refined meshes.

Without these modifications, small but systematic angular momentum errors introduce spurious torques that drive outward artificial radial gas transport across the entire domain. This erroneous flux alters the gas surface density profile, including the depth of planet-induced gaps and the outer pressure gradient, and becomes more significant relative to viscous transport at lower $\alpha$. All Athena++ results in this paper include these corrections.

\clearpage
\bibliographystyle{aasjournalv7}
\bibliography{references}

\end{document}